\documentclass[apjl,numberedappendix,twocolappendix]{openjournal}

\usepackage[utf8]{inputenc}
\usepackage[english]{babel}
\usepackage{amsmath}
\usepackage{xcolor}
\usepackage{orcidlink}
\usepackage{hyperref}
\usepackage{natbib}
\hypersetup{
    unicode,
    colorlinks=true,
    linkcolor=linkcolor,
    citecolor=linkcolor,
    filecolor=linkcolor,
    urlcolor=linkcolor,
}
\definecolor{linkcolor}{rgb}{0.0,0.3,0.5}
\graphicspath{ {./figs/} }

\providecommand{\apj}{ApJ}
\providecommand{\apjl}{ApJL}
\providecommand{\apjs}{ApJS}

\providecommand{\mnras}{MNRAS}
\providecommand{\aap}{A\&A}

\newcommand{\vecx}{\boldsymbol{x}}

\newcommand{\vecn}{\boldsymbol{n}}

\newcommand{\vecF}{\boldsymbol{F}}
\newcommand{\vecy}{\boldsymbol{y}}

\newcommand{\matU}{\mathbfss{U}}
\newcommand{\matF}{\mathbfss{F}}

\newcommand{\tenI}{\mathsf{I}}

\newcommand{\vecu}{\boldsymbol{u}}
\newcommand{\vecB}{\boldsymbol{B}}
\newcommand{\vecPi}{\boldsymbol{\Pi}}

\newcommand{\muA}{\mu_A}
\newcommand{\rA}{\rho_A}
\newcommand{\cB}{c_B}
\newcommand{\cBz}{c_{B,0}}

\newtheorem{prop}{Proposition}

\newenvironment{proof}{\par\noindent\textit{Proof.}\ }{\hfill$\square$\par\medskip}

\newcommand{\mathbfss}[1]{\textbf{\textsf{#1}}}

\newcommand{\eg}{\textit{e.g.},\,}

\newcommand{\quokka}{\textsc{Quokka}}
\newcommand{\honghu}{\textsc{Honghu}}

\AtBeginDocument{%
}

\newcommand{\aref}[1]{\hyperref[#1]{Appendix~\ref{#1}}}

\begin{document}

\title{An adaptive Boris correction for magnetohydrodynamics}

\author{Chong-Chong He\,\orcidlink{0000-0002-2332-8178}}
\email{chongchong.he@anu.edu.au}
\affiliation{Research School of Astronomy and Astrophysics, Australian National University, 233 Mount Stromlo Road, Stromlo, ACT 2612, Australia}

\begin{abstract}
Explicit magnetohydrodynamic (MHD) simulations of strongly magnetised, low-density plasma face a severe time-step limit when the Alfv\'en speed exceeds flow speeds by orders of magnitude. The Boris correction eases this limit with a reduced speed of light $\cB$ that caps wave speeds via extra plasma inertia, but a global $\cB$ slows waves everywhere, even in cells that do not limit the step. Here we propose an adaptive Boris correction that assigns each cell the \textit{minimum} inertia required for stability at the time step set by a floor $\cBz$, derived from a von~Neumann analysis of explicit HLL or HLLD updates on a symmetric hyperbolic Boris system that remains well-posed at all flow speeds. The resulting limiter has no tunable parameters beyond $\cBz$, uses only local operations and two-inertia HLL or HLLD fluxes with no extra communication, and recovers ideal MHD wherever fast waves already fit within the step. We implement our method in \honghu{} and in a feature branch of \quokka{}, and test it against the classical global Boris correction. Our scheme cuts errors by a factor of $2$ to $3$ in a shock tube and up to $20$ in the Orszag--Tang vortex at roughly the same time step, and achieves the same accuracy in a three-dimensional coronal loop with half the steps of the global scheme (about a tenth of those of ideal MHD). Where a static magnetised cavity sets the time step, our scheme matches ideal-MHD accuracy in $5$ to $500$ times fewer steps, whereas the global scheme incurs large phase errors at the same step count. However, gains are smaller where waves must cross the low-density gas, and in a domain-filling standing wave the varying inertia does not conserve the wave energy, unless the step is short enough that no cell needs inertia.
\end{abstract}


\maketitle

\section{Introduction}
\label{sec:intro}

Magnetohydrodynamics (MHD) governs gas dynamics across a wide range of astrophysical environments -- including the solar corona above active regions \citep[\eg][]{Rempel17a, Chen22a}, planetary magnetospheres \citep[\eg][]{Lyon04a, Toth12a, Zhang19a}, accretion disc coronae \citep[\eg][]{Miller00a}, and star-forming molecular clouds \citep[\eg][]{Li06a}. Most modern grid-based MHD codes evolve these systems using explicit, shock-capturing finite-volume updates. Explicit schemes require only nearest-neighbour ghost-zone exchanges and involve no non-local linear solves, making them highly suitable for adaptive mesh refinement (AMR) hierarchies and massively parallel graphics processing unit (GPU) architectures. However, explicit integration requires the time step to satisfy the Courant--Friedrichs--Lewy (CFL) condition, $\Delta t\lesssim\Delta x/(|\vecu|+c_f)$, where $c_f$ is the fast magnetosonic speed \citep{Courant28a}. Where strong magnetic fields thread tenuous plasma, the Alfv\'en speed $v_A=|\vecB|/\sqrt\rho$ can exceed bulk gas velocities by orders of magnitude, so a small volume of low-density gas can dictate the time step of the entire simulation. An artificial density floor eases this bottleneck, but at the price of injecting spurious mass, momentum, and thermal energy into the domain \citep{Matsumoto19a}.

The Boris correction \citep{Boris1970} relieves this stiffness by retaining the leading part of the displacement current evaluated with the ideal-MHD electric field $\boldsymbol{E}=-\vecu\times\vecB$, while replacing the true speed of light with a much smaller reduced value $\cB$. Physically, the resulting electromagnetic momentum imparts an extra inertia $\rA=B^2/\cB^2$ to plasma motion perpendicular to $\vecB$ \citep[][Eq.~A8]{Rempel17a}, which caps the Alfv\'en speed on a static background at $v_A/(1+v_A^2/\cB^2)^{1/2}<\cB$ \citep[\eg][]{Chatterjee20a, Luo26a}. Simplified variants that keep this extra inertia while dropping higher-order relativistic terms are now widely adopted across solar, magnetospheric, and star-formation codes \citep[\eg][]{Claudepierre10a, Rempel17a, Matsumoto19a, Chatterjee20a, Warnecke20a, Matsumoto24a, Jiang26a, Luo26a}.

Existing Boris-corrected schemes face two significant challenges. First, applying a single value of $\cB$ across the entire domain slows \textit{every} wave whose speed approaches $\cB$ and degrades wave propagation even in dense or weakly magnetised regions whose ideal Courant step is already much larger than the global $\Delta t$. Several authors have attempted to localise the modification. For instance, \citet{Rempel17a} adjusts $\cB$ in time to track the peak flow speed and sharpens the algebraic transition function so that the extra inertia acts over a smaller volume, and \citet{Chatterjee20a} activates the correction only above the solar photosphere. Despite these efforts, the active region or wave-speed ceiling must still be chosen \textit{ad hoc} by the user, so the user-chosen cap sets $\Delta t$ rather than $\Delta t$ determining the local cap. A second challenge, which has received less attention until recently, is mathematical well-posedness and stability in moving flows: \citet{Matsumoto19a} found that fast magnetosonic waves become unstable on sufficiently fast moving backgrounds in their conservative simplified Boris schemes, attributed this failure to their governing equations, and recommended keeping $\cB$ several times larger than the maximum flow velocity.

This situation motivates our goal of a Boris correction that achieves the best of both worlds: the large time step of a global Boris correction, and ideal MHD wherever that step already resolves the local fast waves. Following the adaptive reduced speed of light approximation \citep[ARSA;][]{He2026}, we give each cell the least inertia that keeps its explicit update stable at the time step set by a constant floor $\cBz$.

The remainder of this paper is organised as follows. We begin in \autoref{sec:boris} by reviewing the simplified Boris equations, showing why their conservative formulation loses hyperbolicity on moving backgrounds, and deriving our symmetric hyperbolic time-weighted Boris system. Then, in \autoref{sec:adaptive_boris}, we establish the fast-wave Courant stability limit (\autoref{ssec:courant}) and invert it into our cell-by-cell adaptive algorithm with consistent two-inertia Riemann fluxes (\autoref{ssec:algorithm}). In \autoref{sec:tests}, we describe our implementations in \honghu{} and in a feature branch of \quokka{}, and present a suite of one-, two-, and three-dimensional tests comparing our scheme against ideal MHD and both classical and sharpened global Boris corrections. Finally, we discuss energy conservation, limitations, and relation to previous work in \autoref{sec:discussion}, and summarise our main findings in \autoref{sec:summary}.

\section{The Boris correction}
\label{sec:boris}

In this section we review ideal MHD and the simplified conservative Boris equations of \citet{Matsumoto19a}, isolate the time-derivative term that causes trouble on moving backgrounds, and formulate our time-weighted Boris system.

\subsection{Ideal MHD and the simplified Boris equations}
\label{ssec:mhd}

Working in an inertial (lab) reference frame and in units where the magnetic permeability is absorbed into $\vecB$, the fluid conservation laws of source-free ideal MHD are
\begin{align} \label{eq:hyper}
  \frac{\partial \matU}{\partial t}+\nabla \cdot\matF_{\matU}=0,
\end{align}
where
\begin{equation}
  \label{eq:G}
  \matU=\left[
    \begin{array}{c}
      \rho \\
      \rho \vecu \\
      e_{\rm tot}
    \end{array}\right], \;
  \matF_{\matU} = \left[
    \begin{array}{c}
      \rho \vecu \\
      \rho \vecu \otimes \vecu + (p + \frac{1}{2} B^2) \tenI - \vecB\otimes\vecB \\
      (e_{\rm tot} + p + \frac{1}{2} B^2) \vecu - (\vecu \cdot \vecB) \vecB
    \end{array}\right]
\end{equation}
are the vectors of conserved fluid quantities and ideal-MHD fluxes, respectively; here $\rho$ is the mass density, $\vecu$ is the gas velocity, $p$ is the thermal pressure, $\vecB$ is the magnetic field, $\tenI$ is the identity tensor, and $\otimes$ denotes the outer product, $(\vecu\otimes\vecB)_{ij} = u_i B_j$. We close the system with an ideal-gas equation of state, so the total energy density is
\begin{equation}
e_\mathrm{tot} = e_\mathrm{int} + \frac{1}{2}\rho u^2 + \frac{1}{2}B^2,
\label{eq:energy_def}
\end{equation}
where $e_\mathrm{int} = p/(\gamma-1)$ is the internal energy density for adiabatic index $\gamma$, $u^2 \equiv \vecu\cdot\vecu$, and $B^2 \equiv \vecB\cdot\vecB$. The magnetic field evolves according to the ideal induction equation,
\begin{align}
\frac{\partial \vecB}{\partial t}-\nabla \times(\vecu \times \vecB)=0,
\label{eq:induction}
\end{align}
subject to the divergence-free constraint $\nabla\cdot\vecB=0$; in our finite-volume implementations, $\vecB$ is represented on staggered cell faces via constrained transport.

Along any unit vector $\vecn$, ideal MHD has seven characteristic speeds in the lab frame: the entropy speed $u_n\equiv\vecu\cdot\vecn$, and three symmetric wave pairs $u_n\pm c_k$ for $k\in\{f,a,s\}$, denoting the fast magnetosonic, Alfv\'en, and slow magnetosonic branches, respectively. Defining the adiabatic sound speed $a$, Alfv\'en speed $v_A$, and normal Alfv\'en speed $v_{A,n}$ via $a^2\equiv\gamma p/\rho$, $v_A^2\equiv B^2/\rho$, and $v_{A,n}^2\equiv(\vecB\cdot\vecn)^2/\rho$, the fluid-frame wave speeds satisfy
\begin{align}
c_a^2 &= v_{A,n}^2, \nonumber\\
c_{f,s}^2 &= \frac{1}{2}\left[a^2+v_A^2 \pm \sqrt{(a^2+v_A^2)^2-4a^2v_{A,n}^2}\right],
\label{eq:ideal_wave_speeds}
\end{align}
where the upper and lower signs correspond to the fast and slow modes, respectively.

The simplified Boris system of \citet[][Eqs.~1--9]{Matsumoto19a} keeps the ideal-MHD fluxes and induction equation unchanged, but replaces the conserved momentum density $\rho\vecu$ by $(\rho+\rA)\vecu$, with the modified state vector
\begin{equation}
\matU_B =
\begin{bmatrix}
\rho \\
(\rho+\rA)\vecu \\
e_\mathrm{tot}
\end{bmatrix},
\qquad
\rA = \frac{B^2}{\cB^2},
\label{eq:boris_state}
\end{equation}
where $\cB$ is the reduced speed of light and $\rA$ is the artificial electromagnetic inertia per unit volume. We characterise the strength of the modification by the dimensionless inertia enhancement factor
\begin{equation}
\muA \equiv 1 + \frac{\rA}{\rho} = 1 + \frac{v_A^2}{\cB^2} \geq 1.
\label{eq:gammaA}
\end{equation}

For linear perturbations about a spatially uniform background at rest ($\vecu_0=0$), the momentum equation linearises to
\begin{equation}
\muA\rho_0\,\partial_t\delta\vecu
= -\nabla\delta p + (\nabla\times\delta\vecB)\times\vecB_0,
\label{eq:boris_linear_momentum}
\end{equation}
where subscript $0$ denotes the static background state on which $\muA$ is evaluated, while the linearised continuity, pressure, and induction equations retain their ideal-MHD forms. Consequently, all three propagating wave families are slowed uniformly:
\begin{equation}
c_{k,B} = \gamma_A c_k,
\qquad k\in\{f,a,s\},
\label{eq:boris_static_speeds}
\end{equation}
where, following \citet{Matsumoto19a}, $\gamma_A\equiv\muA^{-1/2}=(1+v_A^2/\cB^2)^{-1/2}$ is the factor by which the correction slows the waves; the entropy mode remains stationary. Note that this simplified scalar inertia acts isotropically and therefore also slows acoustic waves propagating parallel to $\vecB$ by $\gamma_A$. In the magnetically dominated regime $v_A\gg\cB$ and $v_A\gg a$, the fast speed approaches $\cB$ and the Alfv\'en speed approaches $\cB|\cos\theta|$ (for propagation angle $\theta$ relative to $\vecB_0$). On the other hand, $\cB$ is \textit{not} an unconditional ceiling when thermal pressure dominates: for propagation perpendicular to $\vecB_0$, $c_{f,B}^2=(a^2+v_A^2)/(1+v_A^2/\cB^2)$, which exceeds $\cB^2$ whenever $a>\cB$.

Crucially, the simple scaling in \autoref{eq:boris_static_speeds} holds \textit{only} on a static background; on a moving background, the true characteristic speeds cannot be obtained merely by shifting $c_{k,B}$ by $u_n$. To see why the conservative formulation of \citet{Matsumoto19a} runs into difficulty when $\vecu\neq0$, we expand $\partial_t[(\rho+\rA)\vecu]+\nabla\cdot\vecPi=0$ (where $\vecPi$ is the ideal momentum flux in \autoref{eq:G}) using mass conservation:
\begin{equation}
(\rho+\rA)\,\partial_t\vecu
+ \rho(\vecu\cdot\nabla)\vecu
+ \vecu\,\partial_t\rA
= -\nabla p + (\nabla\times\vecB)\times\vecB.
\label{eq:mmt_mom}
\end{equation}
Beyond multiplying $\partial_t\vecu$ by $\rho+\rA$, the conservative momentum derivative introduces the extra term $\vecu\,\partial_t\rA=(2\vecu/\cB^2)\vecB\cdot\partial_t\vecB$. Even for constant $\cB$, substituting $\partial_t\vecB$ from the induction equation couples spatial derivatives of $\vecu$ and $\vecB$ into the momentum equation whenever $\vecu\neq0$, and alters the principal part of the PDE system; if $\cB$ also depends on the local state, as an adaptive scheme requires, $\partial_t\rA$ introduces still further state derivatives. We therefore remove $\vecu\,\partial_t\rA$ altogether by placing the extra inertia on $\partial_t\vecu$ alone.

\subsection{The time-weighted Boris system}
\label{ssec:tw}

Physically, the role of the extra inertia in a Boris scheme is solely to slow the fast magnetosonic and Alfv\'en waves that restrict the explicit time step -- it does \textit{not} represent real mass whose momentum must be conserved when the field or numerical cap changes. Following the strategy of the ARSA \citep{He2026}, we treat $\rA(\vecx,t)\geq0$ as a prescribed coefficient field multiplying only the velocity time derivative, and replace \autoref{eq:mmt_mom} by
\begin{equation}
(\rho+\rA)\,\partial_t\vecu
+ \rho(\vecu\cdot\nabla)\vecu
= -\nabla p + (\nabla\times\vecB)\times\vecB.
\label{eq:tw_mom}
\end{equation}
In our discrete algorithm, $\rA$ is evaluated from the state, cell by cell, at the start of each time step and held frozen throughout all Runge--Kutta stages of that step. Note that it is $\rA$ that is frozen during a step, not $\muA=1+\rA/\rho$, which evolves with $\rho$. \autoref{eq:tw_mom} is the isotropic counterpart of the momentum equation introduced by \citet[][Eq.~A8]{Rempel17a}, whose inertial enhancement acts perpendicular to $\vecB$.

Placing $\rA$ on $\partial_t\vecu$ alone has two immediate advantages. First, every smooth steady state of ideal MHD ($\partial_t=0$) remains an exact steady state of the modified equations regardless of how $\rA(\vecx)$ varies in space, and ideal MHD is recovered smoothly as $\rA\to0$. Second, changing the numerical correction in time cannot spuriously accelerate a uniform, force-free flow: for such a flow, the conservative equation of \citet{Matsumoto19a} with a time-varying $\cB$ yields $\partial_t\vecu=-[\vecu/(\rho+\rA)]\,\partial_t\rA\neq0$, whereas \autoref{eq:tw_mom} gives $\partial_t\vecu=0$ identically. On a static background, both formulations share the exact linear wave speeds of \autoref{eq:boris_static_speeds}.

Modifying the momentum equation requires a compatible energy closure so that thermal pressure evolves physically. We retain the ideal continuity and induction equations alongside the unmodified adiabatic pressure equation,
\begin{equation}
\partial_t p + \vecu\cdot\nabla p + \gamma p\,\nabla\cdot\vecu = 0.
\label{eq:tw_pressure}
\end{equation}
For smooth flows with $\rA$ frozen in time ($\partial_t\rA=0$; we return to a time-varying $\rA$ in \autoref{ssec:energy}), taking the dot product of \autoref{eq:tw_mom} with $\vecu$ and adding the internal and magnetic energy equations yields the conservation law
\begin{equation}
\partial_t e_B + \nabla\cdot\vecF_e=0,
\qquad e_B\equiv e_\mathrm{tot}+\frac{1}{2}\rA u^2,
\label{eq:tw_energy}
\end{equation}
where $\vecF_e=(e_\mathrm{tot}+p+B^2/2)\vecu-(\vecu\cdot\vecB)\vecB$ is the unmodified ideal-MHD energy flux. To understand the physical meaning of the extra term $\tfrac12\rA u^2$, recall that with a reduced speed of light $\cB$ and $\rA=B^2/\cB^2$, the electric field $\boldsymbol{E}=-\vecu\times\vecB$ carries energy density $E^2/(2\cB^2)=(u_\perp^2/\cB^2)B^2/2$; our isotropic inertia simply extends this reduced-light-speed electric energy to all three components of $\vecu$. Mass conservation similarly casts \autoref{eq:tw_mom} into conservative form, $\partial_t[(\rho+\rA)\vecu]+\nabla\cdot\vecPi=0$. Thus, within each frozen-$\rA$ step, the fluid state vector
\begin{equation}
\matU_{\rm tw}=
\begin{bmatrix}
\rho \\
(\rho+\rA)\vecu \\
e_\mathrm{tot}+\tfrac12\rA u^2
\end{bmatrix}
\label{eq:tw_state}
\end{equation}
obeys a strict conservation law with the standard ideal-MHD fluxes (\autoref{ssec:implementation}). We refer to \autoref{eq:tw_mom} together with the ideal continuity and induction equations and the pressure equation (\autoref{eq:tw_pressure}) as the time-weighted Boris system.

\citet{Matsumoto19a} observed that fast magnetosonic waves propagating across $\vecB$ become unstable on sufficiently fast moving backgrounds under both Boris-HLL and Boris-HLLD, attributing the instability to their governing equations (their Sect.~3.4). Their conservative system does lose hyperbolicity in some moving flows, though not at every state where they report the instability (\aref{app:mmt19}): for example, at $\rho=\cB=B_y=1$, $a=0.5\,\cB$, and $u_x=2\,\cB$ ($\gamma=5/3$), two of its compressive characteristic speeds along $x$ form a complex-conjugate pair, $(0.18\pm0.89i)\,\cB$. Once characteristic speeds become complex, short-wavelength modes grow at rates proportional to wavenumber ($|k|\,|\operatorname{Im}\lambda|$); the initial-value problem is then ill-posed, and no reduction of $\Delta t$ can restore convergence as the grid is refined. At strong fields, where their equations remain hyperbolic, the instability comes instead from the outer wave speeds of their Riemann solvers (\aref{app:mmt19}).

By contrast, for $\rho>0$, $p>0$, and \textit{any} prescribed $\rA(\vecx,t)\geq0$, our time-weighted Boris system is symmetric hyperbolic at every bulk flow velocity. To see why, write the one-dimensional system in the primitive variables $(p,\vecu,\vecB_\perp,s)$, with $s$ the specific entropy, as $\mathsf{S}_0\partial_t\mathbf{v}+\mathsf{S}_1\partial_n\mathbf{v}=0$: the spatial matrix $\mathsf{S}_1$ is the symmetric matrix of ideal MHD, and placing $\rA$ on $\partial_t\vecu$ alone merely replaces $\rho$ by $\rho+\rA$ in the positive-definite matrix $\mathsf{S}_0$ (\aref{app:tw_hyperbolicity}). Symmetric hyperbolicity guarantees a complete set of real characteristic modes and an energy norm that bounds perturbation growth while the state and coefficients remain smooth. We give the characteristic speeds in closed form in \autoref{ssec:courant}, where they set the stability limit of the explicit update.

\section{An adaptive Boris correction}
\label{sec:adaptive_boris}

Having established a Boris-corrected system that remains symmetric hyperbolic for any $\rA(\vecx,t)\geq0$, we now choose $\rA$ cell by cell: we derive the explicit stability limit of the time-weighted update and invert it for the least inertia that a given time step requires.

\subsection{The fast-wave Courant condition}
\label{ssec:courant}

We first determine the explicit time-step limit of the time-weighted equations. Including the transverse magnetic field, a one-dimensional update evolves the seven-component auxiliary conserved state
\begin{equation}
\mathbf{Q}=\left(\rho,\ (\rho+\rA)\vecu,\ e_B,\ \vecB_\perp\right)^T,
\label{eq:stability_state}
\end{equation}
whose characteristic speeds follow from a plane-wave perturbation $\exp[ik(x_n-\lambda t)]$ about a uniform state with uniform frozen $\rA$. Because $\rA$ multiplies only $\partial_t\vecu$, the momentum equation turns the factor $\rho(\lambda-u_n)$ of ideal MHD into $\rho(\muA\lambda-u_n)$, while the unmodified continuity, pressure, and induction equations still relate the restoring force of the wave to its velocity amplitude exactly as in ideal MHD. The wave amplitude $\delta\vecu$ therefore satisfies $\rho(\muA\lambda-u_n)(\lambda-u_n)\,\delta\vecu=\mathsf{K}\,\delta\vecu$, where $\mathsf{K}$ is the restoring-force matrix of ideal MHD, whose eigenvalues are $\rho c_k^2$. Along $\vecn$, the seven characteristic speeds are thus $\lambda=u_n$ and the three pairs of roots of
\begin{equation}
(\muA\lambda-u_n)(\lambda-u_n)=c_k^2,
\qquad k\in\{f,a,s\},
\label{eq:tw_speeds}
\end{equation}
whose discriminant $(\muA-1)^2u_n^2+4\muA c_k^2$ is nonnegative for every $u_n$, with no upper limit on $|u_n|/\cB$. For $\muA=1$ they are the ideal speeds $u_n\pm c_k$, and at rest they are $\pm\gamma_A c_k$ (\autoref{eq:boris_static_speeds}). The fast pair is
\begin{equation}
\lambda_f^\pm=
\frac{(1+\muA)u_n\pm
\sqrt{(\muA-1)^2u_n^2+4\muA c_f^2}}{2\muA}.
\label{eq:boris_outer_speeds}
\end{equation}
For linear perturbations about a uniform state (moving or at rest) with uniform frozen $\rA$, the first-order time-weighted HLL and HLLD updates share the \textit{exact} same one-dimensional von~Neumann stability boundary. With an ideal gas ($\rho,p>0$), constant $B_n$, and outer signal bounds that reduce to $\lambda_f^\pm$ at equal states, both forward Euler and second-order strong-stability-preserving Runge--Kutta (SSP-RK2) integration require
\begin{equation}
\boxed{\frac{\Delta t}{\Delta x}\,S\leq1,\qquad
S\equiv\max(|\lambda_f^-|,|\lambda_f^+|),}
\label{eq:boris_cfl_boundary}
\end{equation}
where $S$ is the fastest signal speed relative to the grid along $\vecn$. Since $\lambda_f^++\lambda_f^-=(1+\muA)u_n/\muA$ has the sign of $u_n$, the larger of $|\lambda_f^\pm|$ is the root on the side of the flow, so that
\begin{equation}
S=\frac{(1+\muA)|u_n|+
\sqrt{(\muA-1)^2u_n^2+4\muA c_f^2}}{2\muA}.
\label{eq:boris_max_signal}
\end{equation}
This condition is both necessary and sufficient for the linearised one-dimensional problem with either flux; we prove it for the time-weighted HLL flux in \aref{app:boris_hll}, and for the time-weighted HLLD flux, without the low-Mach and shock-blending corrections of the production solver, in \aref{app:boris_hlld}. Because $S$ decreases monotonically as $\muA$ grows, the condition fixes, for a given step, the least uniform inertia with which the linear update is stable. Resolving the contact and Alfv\'en waves in HLLD sharpens their representation without relaxing the fast-wave Courant limit.

Physically, \autoref{eq:boris_cfl_boundary} simply states that the fastest characteristic wave may travel at most one cell per time step. For $\muA=1$, $S=|u_n|+c_f$ and we recover ideal MHD. As $\muA\to\infty$, $S$ decreases monotonically towards $|u_n|$: adding plasma inertia relaxes the magnetosonic wave-speed constraint but leaves the advective Courant limit untouched. In the conservative schemes of \citet{Matsumoto19a}, waves become unstable once the flow exceeds about half of $\cB$ at weak fields (and $0.35$--$1\,\cB$ at strong fields, depending on the solver), an instability attributed to the equations rather than to the step (their Sect.~3.4). Our scheme, by contrast, is guaranteed to be stable for linear waves whenever the step satisfies \autoref{eq:boris_cfl_boundary}, and it runs stably in every test of \autoref{sec:tests}, including across jumps in $\rA$.

In two and three dimensions, a Fourier mode has a phase change per cell in each direction, and the unsplit update applies the transport of every direction at once. The eigenvalues of this sum are not the sums of the directional eigenvalues, because the Jacobians of different directions do not commute; norms, however, are subadditive. In the energy norm of a common symmetriser every directional update is normal, so its norm equals its spectral radius, and the multidimensional update is a convex combination of one-dimensional updates at the summed Courant number. For the unsplit first-order time-weighted HLL update with the source term $-(\nabla\cdot\vecB)(0,\vecB,\vecu\cdot\vecB,\vecu)$ of \citet{Powell99a} added to the mass, momentum, energy, and induction equations -- a non-conservative term that vanishes for divergence-free fields and that our conservative update omits, but which gives multidimensional MHD a common symmetriser -- this proves stability under the directional-sum condition
\begin{equation}
\Delta t\sum_d\frac{S_d}{\Delta x_d}\leq1,
\label{eq:multid_cfl_tested}
\end{equation}
where $S_d$ is the largest directional signal speed along axis $d$; on a background at rest the condition is also necessary (\autoref{prop:hll_multid}). Without the source term no common symmetriser exists, and for this conservative update spectral scans in two and three dimensions find no instability under the same condition (\aref{app:boris_hll}). The Courant numbers of the $D$ directions thus add up: with the same signal speed in every direction, the stable step is $D$ times shorter than in one dimension. Both \honghu{} and \quokka{} already impose this limit through their Courant number, $C\leq1/D$, and the signal-speed budget of the adaptive rule inherits it (\autoref{ssec:algorithm}).

\subsection{The algorithm: the least inertia for a given time step}
\label{ssec:algorithm}

In a standard explicit run, the global time step is set by the single fastest cell on the grid, so most cells have unused Courant budget; our algorithm uses that slack to remove or reduce artificial inertia everywhere else without shortening the time step. This method applies to any explicit Godunov-type MHD scheme whose stability limit is the fast-wave Courant condition of \autoref{eq:boris_cfl_boundary}.

We invert this condition for the least inertia each cell needs at a given time step. A time step $\Delta t$ taken at Courant number $C$ grants every cell on a grid level with minimum cell spacing $h=\min_d\Delta x_d$ the signal-speed budget
\begin{equation}
S_*\equiv\frac{C h}{\Delta t}.
\label{eq:adaptive_budget}
\end{equation}
To bound the signal speed of cell $i$ along every grid axis by a single number, we write $S_i(\muA)$ for \autoref{eq:boris_max_signal} evaluated with $|u_n|$ replaced by $w_i=|\vecu_i|$ and $c_f$ by $c_{f,i}=\max_d c_{f,i,d}$, where $c_{f,i,d}$ is the ideal fast magnetosonic speed in cell $i$ along axis $d$; since $S$ grows with $|u_n|$ and $c_f$, $S_i$ bounds the characteristic speeds of the cell along every axis. For $c_{f,i}>0$, $S_i(\muA)$ decreases strictly from its ideal-MHD value $S_i(1)=w_i+c_{f,i}$ towards $w_i$ as $\muA\to\infty$. Thus, any cell whose ideal signal speed already obeys $w_i+c_{f,i}\leq S_*$ satisfies the Courant bound with $\mu_{A,i}=1$ and requires no modification. Conversely, where $w_i+c_{f,i}>S_*$ (with $S_*>w_i$ ensured whenever $\Delta t$ respects advection), solving $S_i(\muA)=S_*$ for $\muA$, that is, $(\muA S_*-w_i)(S_*-w_i)=c_{f,i}^2$ by \autoref{eq:tw_speeds}, gives the least inertia compatible with $\Delta t$:
\begin{equation}
\mu_{A,{\rm need},i}
=\frac{1}{S_*}\left[\frac{c_{f,i}^2}{S_*-w_i}+w_i\right].
\label{eq:adaptive_need}
\end{equation}

We specify a single user parameter -- a floor $\cBz$ for the reduced speed of light -- which defines the maximum permitted extra inertia and enhancement factor in each cell:
\begin{equation}
\rho_{A,{\rm floor},i}=\frac{B_i^2}{\cBz^2},\qquad
\mu_{A,{\rm floor},i}=1+\frac{v_{A,i}^2}{\cBz^2}.
\label{eq:adaptive_floor}
\end{equation}
Setting $\rho_{A,i}=\rho_{A,{\rm floor},i}$ everywhere recovers the classical global mode of our time-weighted scheme. Retaining the Courant number $C$ of the host MHD code, the Boris-allowed time step is
\begin{equation}
\Delta t_B=\frac{C h}{\max_i S_i(\mu_{A,{\rm floor},i})}.
\label{eq:adaptive_timestep}
\end{equation}
Allowing other physics or an output target to shorten the step further yields an actual step $\Delta t\leq\Delta t_B$, so the budget of \autoref{eq:adaptive_budget} satisfies $S_*\geq\max_j S_j(\mu_{A,{\rm floor},j})>w_i$. Each cell then adopts
\begin{equation}
\boxed{\begin{aligned}
\mu_{A,i}
&=\min\left\{\mu_{A,{\rm floor},i},
\max\left[1,\mu_{A,{\rm need},i}\right]\right\},\\
\rho_{A,i}&=(\mu_{A,i}-1)\rho_i.
\end{aligned}}
\label{eq:adaptive_rule}
\end{equation}
Any smaller factor in a corrected cell would give $S_i>S_*$. The floor inertia, that of the global Boris correction with $\cB=\cBz$, already satisfies $S_i(\mu_{A,{\rm floor},i})\leq S_*$ for every admissible step $\Delta t\leq\Delta t_B$, so $\mu_{A,{\rm need},i}\leq\mu_{A,{\rm floor},i}$: each cell carries at most the inertia of the global correction at the same time step, and the outer minimum in \autoref{eq:adaptive_rule} acts only on a step longer than $\Delta t_B$. Every cell therefore satisfies
\begin{equation}
1\leq\mu_{A,i}\leq\mu_{A,{\rm floor},i},\qquad
S_i(\mu_{A,i})\,\frac{\Delta t}{h}\leq C,
\label{eq:adaptive_consistency}
\end{equation}
corresponding to an effective local light speed $c_{B,i}=B_i/\sqrt{\rho_{A,i}}$ in corrected cells ($\rho_{A,i}>0$) and $c_{B,i}=\infty$ in ideal cells ($\rho_{A,i}=0$). In $D$ dimensions, \autoref{eq:adaptive_consistency} implies $\Delta t\sum_d S_{i,d}/\Delta x_d\leq D C$ since $S_{i,d}\leq S_i$ and $\Delta x_d\geq h$, so $C\leq1/D$ satisfies the directional-sum bound of \autoref{eq:multid_cfl_tested}.

One adaptive time step consists of four stages:
\begin{enumerate}
\item From the current physical state, evaluate $\mu_{A,{\rm floor},i}$ and the Boris-allowed step $\Delta t_B$ via Eqs.~\eqref{eq:adaptive_floor}--\eqref{eq:adaptive_timestep}, and choose the actual step $\Delta t\leq\Delta t_B$ after applying any restrictions from other physics or output times.
\item Compute the budget $S_*$ and frozen inertias $\rho_{A,i}$ from \autoref{eq:adaptive_budget}, \autoref{eq:adaptive_need}, and \autoref{eq:adaptive_rule} across all interior and ghost cells needed for flux evaluation, holding $\rho_{A,i}$ fixed throughout the step.
\item Form the auxiliary state $\mathbf{Q}^n$ using $\rho_{A,i}$ and advance it with the ideal-MHD fluxes, computed at every face by the two-inertia Riemann solver of \aref{ssec:two_inertia_fluxes}. Because $\mathbf{Q}$ jumps across a face where $\rho_{A,L}\neq\rho_{A,R}$ even when the physical state is uniform, this solver keeps each side's own inertia in its auxiliary state and wave speeds, and so preserves any uniform physical flow to machine precision. Denoting the spatial flux-divergence operator at fixed $\rA$ by $\mathcal{L}_{\rho_A}$, the two-stage SSP-RK2 update is
\begin{align}
\mathbf{Q}^{(1)}&=\mathbf{Q}^n+\Delta t\,\mathcal{L}_{\rho_A}(\mathbf{Q}^n), \nonumber\\
\mathbf{Q}^{n+1}&=\tfrac12\mathbf{Q}^n
+\tfrac12\left[\mathbf{Q}^{(1)}
+\Delta t\,\mathcal{L}_{\rho_A}(\mathbf{Q}^{(1)})\right],
\label{eq:adaptive_rk2}
\end{align}
with staggered face-centred magnetic fields evolved concurrently via constrained transport using the same frozen $\rho_{A,i}$ in both stages.
\item Recover the physical state via $\vecu=\mathbf{m}_B/(\rho+\rho_A)$ -- forming physical momentum as $\rho\vecu$ wherever $\rho_A>0$ to avoid catastrophic cancellation at $\rho_A\gg\rho$ -- and $e_\mathrm{tot}=e_B-\tfrac12\rho_Au^2$, keeping this physical state unchanged when $\rho_{A,i}$ is recomputed for the next step.
\end{enumerate}

Evaluating \autoref{eq:adaptive_rule} is a strictly local, non-iterative calculation in each cell. Since stage 2 evaluates $\rho_{A,i}$ in the ghost cells from their own state, the method needs no more inter-processor communication than ideal MHD, which makes it highly suitable for GPU-accelerated codes.

\section{Numerical tests}
\label{sec:tests}

We now present a suite of one-, two-, and three-dimensional numerical tests to validate our analysis and quantify the accuracy and efficiency of the adaptive Boris scheme relative to ideal MHD and global Boris corrections.

\subsection{Implementation in \honghu{} and \quokka{}}
\label{ssec:implementation}

We implement our scheme in \honghu{} \citep{Honghu}, a radiation-MHD testbed written in Julia, and in a feature branch of the GPU-native AMR code \quokka{} \citep{Wibking22a, He24a, He24b, Kriel26a}. The MHD module of \honghu{} mirrors \quokka{} closely: it combines a method-of-lines SSP-RK2 integrator \citep{Shu88a, Gottlieb01a}, piecewise parabolic method (PPM) reconstruction \citep{Colella84a} with shock flattening at steep converging pressure jumps \citep{Miller02a}, the HLLD Riemann solver \citep{Miyoshi05a} augmented with the low-Mach pressure fix and carbuncle-suppressing HLL shock blend of \citet{Minoshima21a}, and constrained transport on face-centred magnetic fields using the face-velocity electromotive force (EMF) of \citet{Kriel26a} with upwind averaging \citep{Londrillo04a}. Whereas \honghu{} runs natively in one, two, and three dimensions and omits first-order flux fallback, \quokka{}'s MHD solver is three-dimensional and includes a first-order fallback; in \honghu{}, $c_{f,i}$ (\autoref{ssec:algorithm}) is always maximised over all three coordinate axes so that a two-dimensional run matches a thin periodic three-dimensional slab.

In both codes, persistent state arrays store the physical variables $(\rho,\rho\vecu,e_\mathrm{tot})$, while the auxiliary variables of \autoref{eq:tw_state} are formed on the fly inside each Runge--Kutta stage. The constrained-transport EMFs use the two-inertia wave-speed bounds, and faces where $\rho_{A,L}=\rho_{A,R}=0$ revert to the unmodified ideal solver. Consequently, when $\rA=0$ everywhere, every update is bitwise identical to ideal MHD. For comparison, both codes also implement the classical global correction, with the inertia $\rA=B^2/\cBz^2$ of \citet{Matsumoto19a} in every cell but our time-weighted equations, and the sharpened global form of \citet{Rempel17a} (\autoref{ssec:test_rempel}). With $\cBz=\infty$, the global mode runs ideal MHD under the scalar step rule of \autoref{eq:adaptive_timestep}; all ideal-MHD baselines use this setting, so that step counts compare like with like.

Unless stated otherwise, all runs use \honghu{} in the native dimensionality of each problem, with $\gamma=5/3$ and $C=0.3$, which satisfies $C\leq1/D$ in three dimensions. In \honghu{}, we reconstruct the specific internal energy, as \quokka{} does, rather than the gas pressure, which is the default of \honghu{}; the pulse test of \autoref{ssec:test_pulse} reconstructs the gas pressure instead (\autoref{ssec:limitations}). \honghu{} resets any cell whose density or pressure falls below a small positive floor, and we report the number of such floor repairs in a run: a run that needs none has kept every cell positive on its own. Reported differences from ideal MHD are mean absolute cellwise differences on the same grid; they measure the model departure introduced by the Boris modification rather than discretisation error relative to a continuum limit. Every number and figure from a simulation is produced by a single script, \texttt{examples/boris\_paper.jl}, in \honghu{}.

\subsection{Orszag--Tang vortex}
\label{ssec:test_vortex}

We begin with the two-dimensional compressible vortex of \citet{Orszag79a}, which tests multidimensional shock interactions and stability when bulk flow speeds exceed $\cBz$. Following \citet[][Sect.~3.5]{Matsumoto19a}, rescaled from $[0,2\pi]^2$ to the periodic unit square $[0,1]^2$, we set $\rho=\gamma^2$, $p=\gamma$, $\vecu=(-\sin2\pi y,\sin2\pi x)$, and $\vecB=(-\sin2\pi y,\sin4\pi x)$ on $128^2$ cells and integrate to $t=0.5$, with both corrections at $\cBz=10$, $2$, $1$, $0.5$, $0.1$, and $0.01$.

\begin{figure}
\centering
\includegraphics[width=\textwidth]{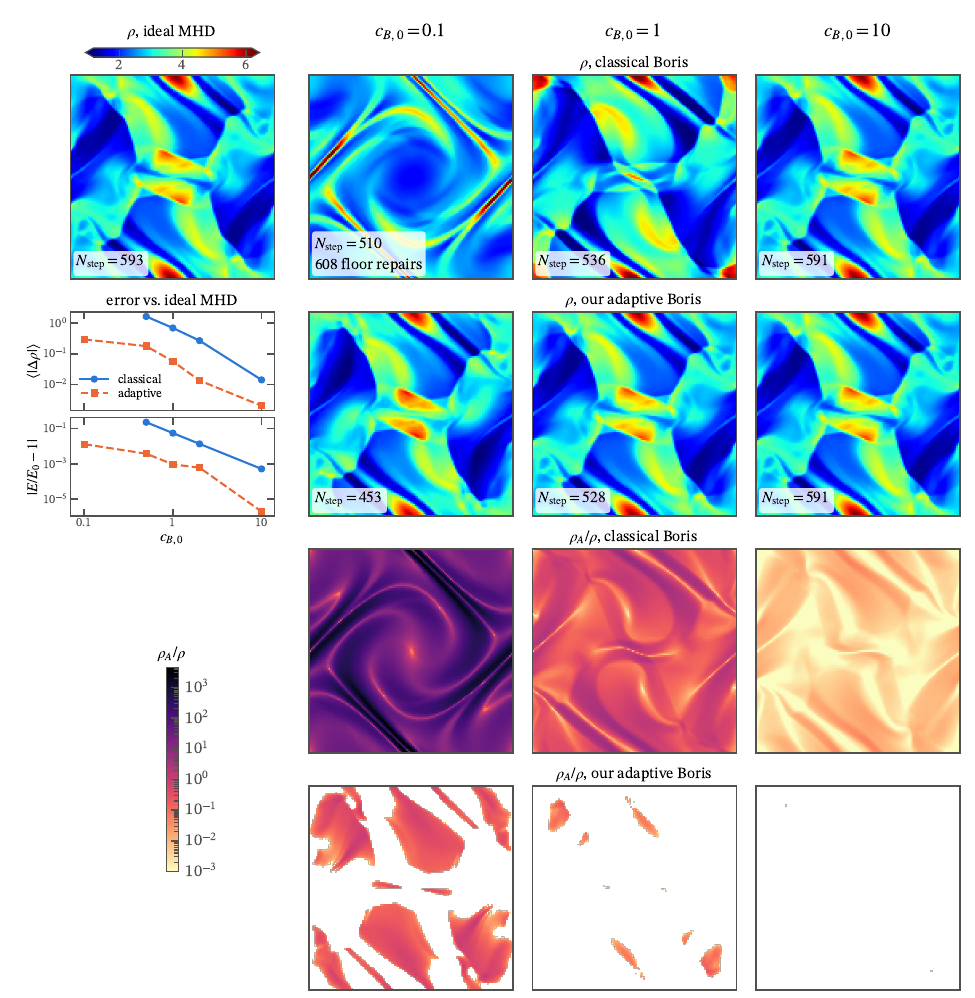}
\caption{Orszag--Tang vortex at $t=0.5$ ($128^2$ cells) at $\cBz=0.1$, $1$, and $10$. Top two rows: gas density of the classical global and of our adaptive Boris correction, annotated with total step counts and, where any, floor repairs; all panels share the density scale of ideal MHD (top left), outside which values saturate. Bottom two rows: excess inertia $\rA/\rho$ in the final full step (logarithmic scale; white indicates $\rA=0$). The left column also shows the errors against ideal MHD for $0.1\leq\cBz\leq10$, the mean absolute density difference (upper) and the relative drift in total energy $|E/E_0-1|$ (lower); the classical run at $\cBz=0.1$, which needs floor repairs, is left out.}
\label{fig:vortex}
\end{figure}

The adaptive scheme remains stable at every $\cBz$ we tried, without a single floor repair: down to $\cBz=0.01$, where the initial flow speed reaches $141\,\cBz$, and with $p_{\min}=0.165$ and $0.162$ at $\cBz=0.1$ and $0.01$ against $0.141$ in ideal MHD. The global mode is equally clean down to $\cBz=0.5$, but at $\cBz=0.1$ and $0.01$ its inertia, up to $\rA/\rho=4\times10^3$ and $1\times10^6$, drives the pressure below its floor, so that the runs need $608$ and $1792$ floor repairs (\autoref{fig:vortex}), while the adaptive rule keeps $\max\rA/\rho=2.3$ at $\cBz=0.1$. By contrast, \citet{Matsumoto19a} found a checkerboard instability already at $\cB=1$ wherever the flow exceeds $\cB$, with SFUMATO and Athena++ alike, and therefore recommended keeping $\cB$ several times above the maximum flow speed. The stability of our scheme depends only on the step, through \autoref{eq:boris_cfl_boundary}, and not on $|\vecu|/\cBz$; the next subsection tests this on a uniform moving background, and \aref{app:mmt19} shows why the schemes of \citeauthor{Matsumoto19a} fail there.

As shown in \autoref{fig:vortex}, the adaptive density map at $\cBz=1$ is nearly indistinguishable to the eye from ideal MHD and remains close to it at $\cBz=0.1$, whereas the classical global runs are visibly distorted at $\cBz=1$ and severely so at $\cBz=0.1$. The bottom two rows of \autoref{fig:vortex} show why: at $\cBz=10$, $1$, and $0.1$, the adaptive rule activates in only $0.2\%$, $11\%$, and $42\%$ of cells on average, with $\max\rA/\rho=0.015$, $0.45$, and $2.3$ against $0.049$, $6.5$, and $4\times10^3$ in the global runs, and at $\cBz=1$, $t=0.5$ it adds inertia only inside the $4.3\%$ of cells where $|\vecu|+c_f$ exceeds the step budget $S_*=2.45$. Consequently, at $\cBz\geq0.5$ the mean absolute density difference from ideal MHD is $7$--$20$ times smaller than under the global correction at the same $\cBz$, and because the adaptive run carries far less fictitious kinetic energy $\tfrac12\rA u^2$, the drift in physical total energy is $22$--$260$ times smaller (\autoref{fig:vortex}, left column); the adaptive run at $\cBz=0.5$ is still $1.5$ times closer to ideal MHD in density than the global run at $\cBz=2$. Ideal MHD conserves total energy to $|E/E_0-1|=9\times10^{-15}$ and reaches a minimum pressure $p_{\min}=0.141$; the adaptive $p_{\min}$ stays within $1\%$ of it at $\cBz=1$ and $10$ and lies above it at $\cBz=0.1$ ($0.165$), whereas the global $p_{\min}$ drops to $0.118$ at $\cBz=1$ and to the floor at $\cBz=0.1$.

Because thermal sound speeds rather than $v_A$ set $\Delta t$ in this moderately magnetised flow, neither correction saves many steps: ideal MHD takes $593$ steps, and the global and adaptive runs take $591$ at $\cBz=10$, $536$ and $528$ at $\cBz=1$, and still $510$ and $453$ at $\cBz=0.1$ (\autoref{fig:vortex}). This test therefore probes accuracy and robustness rather than speedup.

\subsection{Linear waves on a moving background}
\label{ssec:test_waves}

This test explains the stability of the vortex and verifies the theory of \autoref{ssec:courant}. First, \citet{Matsumoto19a} found that fast magnetosonic waves on a moving background become unstable in their conservative schemes once $|u_0|$ exceeds about $0.5\,\cB$ for $v_A\lesssim\cB$; for $v_A\gtrsim\cB$, the threshold is about $0.35$--$0.55\,\cB$ for Boris-HLL and $(0.6\text{--}1)\,\cB$ for Boris-HLLD. In \aref{app:mmt19}, we trace the weak-field boundary to a loss of hyperbolicity of their equations, and the strong-field boundary to the outer wave speeds of their Riemann solvers: these shift the reduced fast speed at rest, $\gamma_Ac_f$ (\autoref{eq:boris_static_speeds}), by the flow speed, and so miss the true characteristic speeds on a moving background. Our time-weighted system is hyperbolic at every flow speed, and its HLL and HLLD fluxes are bounded by the true fast speeds (\autoref{eq:boris_outer_speeds}), so we test wave propagation well inside the strong-field unstable region of \citeauthor{Matsumoto19a}. Second, our von~Neumann theorems (\autoref{ssec:courant}) assume linearised first-order fluxes with uniform frozen $\rA$, so we verify both second-order convergence with our full nonlinear PPM and production HLLD solver and the sharpness of the Courant limit $\nu S\leq1$ in code.

\begin{figure}
\centering
\includegraphics[width=\textwidth]{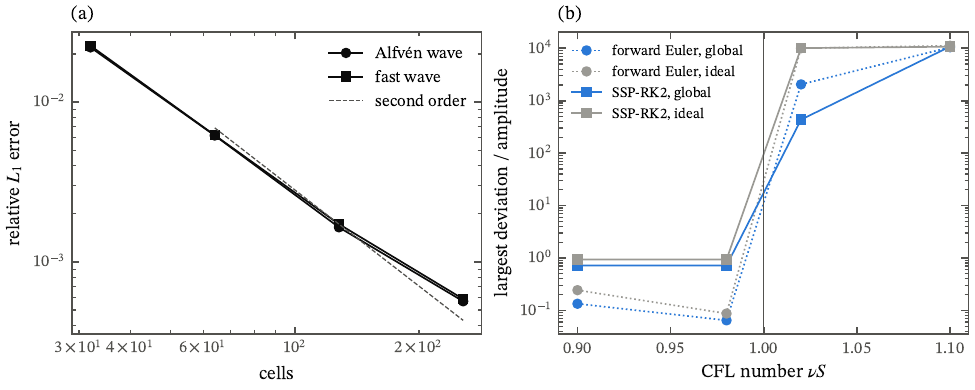}
\caption{Linear waves on a moving background ($v_A=3\,\cB$, $a=0.5\,\cB$, $u_0=1.5\,\cB$, global correction with $\muA=10$). (a) Relative $L_1$ error at $t=0.5$ versus cell count $N$ with PPM and SSP-RK2. (b) Maximum deviation from the exact fast wave (in units of wave amplitude) with velocity noise, piecewise constant reconstruction, and HLLD at $t=2$ (or blow-up above $10^4$), versus the fast-wave Courant number $\nu S$.}
\label{fig:waves}
\end{figure}

We initialise a uniform background with $\rho=1$, $v_A=3\,\cB$, $a=0.5\,\cB$, and flow velocity $u_0=1.5\,\cB$ along $x$, globally corrected with $\cB=1$ so that $\muA=10$. This state lies in the strong-field regime of \citeauthor{Matsumoto19a}, at about three times the flow speed where their Boris-HLL scheme becomes unstable: their equations still have real compressive speeds there ($-1.51$, $0.27$, $1.5$, and $2.59\,\cB$), but their first-order Boris-HLL update with SSP-RK2 at $C=0.7$ amplifies the fastest-growing mode by a factor of $2.2$ per step (\aref{app:mmt19}). We seed right-going Alfv\'en ($\vecB\parallel\hat{\vecx}$) or fast ($\vecB\parallel\hat{\vecy}$) eigenmodes of the time-weighted system with relative amplitude $10^{-6}$ on a periodic unit interval $[0,1]$ of $N$ cells and evolve until $t=0.5$; at this amplitude, nonlinear terms, of relative order $10^{-6}$, lie far below the truncation errors we measure. As shown in \autoref{fig:waves}a, we find excellent agreement with the analytical wave speeds of \autoref{eq:tw_speeds}: relative $L_1$ errors converge at order $1.83$--$1.91$ from $N=32$ to $128$ and at order $1.5$ from $128$ to $256$ -- a slight flattening expected from PPM extremum clipping at smooth wave peaks -- reaching $5.7\times10^{-4}$ (Alfv\'en) and $5.9\times10^{-4}$ (fast) at $N=256$.

We next check the sharpness of the stability boundary in \autoref{eq:boris_cfl_boundary} by switching to piecewise constant reconstruction, adding cell-to-cell velocity noise of the wave amplitude onto the fast wave, and integrating to $t=2$ (or until deviations exceed $10^4$ wave amplitudes) at Courant numbers $\nu S=0.9$, $0.98$, $1.02$, and $1.1$. Note that seeding the velocity rather than density alone is essential: an isolated density perturbation excites only the entropy mode, which advects stably at $u_0$ well below $\nu S=1$ and therefore shows no growth at $\nu S=1.02$. As \autoref{fig:waves}b demonstrates for HLLD (and as we obtain identically with HLL), both the global Boris scheme and ideal MHD remain bounded at $\nu S=0.9$ and $0.98$ and grow at $1.02$ and $1.1$, under forward Euler and SSP-RK2 alike; at $\nu S=0.98$, the Boris run takes $262$ steps versus $594$ for ideal MHD. Overall, these runs verify both the moving-background dispersion relation (with PPM reconstruction and the production HLLD solver) and the sharpness of the one-dimensional fast-wave Courant boundary (with the first-order reconstruction assumed in our analysis).

\subsection{Brio--Wu shock tube}
\label{ssec:test_tube}

\begin{figure}
\centering
\includegraphics[width=\textwidth]{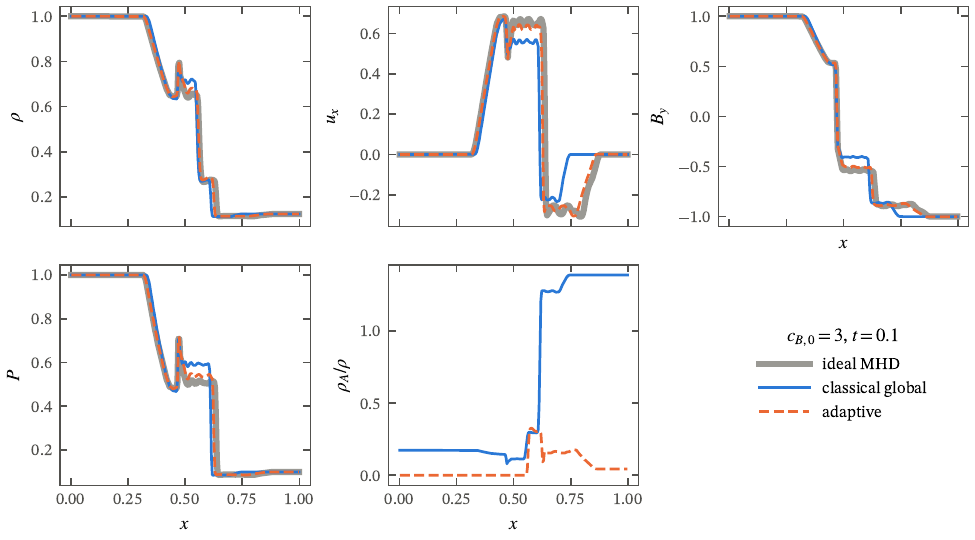}
\caption{Brio--Wu shock tube at $t=0.1$ ($256$ cells): ideal MHD, classical global Boris, and adaptive Boris at $\cBz=3$. The $\rA/\rho$ panel shows the excess inertia during the final full time step.}
\label{fig:tube}
\end{figure}

We next consider the classical shock tube of \citet{Brio88a} to test nonlinear shock capturing when half of the domain is magnetically dominated. Following the setup of \citet[][Sect.~3.2]{Matsumoto19a}, with length and time rescaled by $1/10$, we initialise $(\rho,p,B_y)=(1,1,1)$ for $x<0.5$ and $(0.125,0.1,-1)$ for $x>0.5$, with $B_x=0.75$, $\gamma=5/3$, and outflow boundaries on $256$ cells over $[0,1]$, evolving to $t=0.1$. The Alfv\'en speed is $1.25$ on the left and $3.5$ on the right, and ideal MHD requires $362$ steps. We run both corrections at $\cBz=3$, between the two Alfv\'en speeds, and show the profiles in \autoref{fig:tube}.

The adaptive rule leaves the dense left state uncorrected, activates $\rA>0$ in $47\%$ of the domain on average, and lowers the step-averaged mean $\rA/\rho$ to $0.057$, compared with $0.70$ in the classical global run, which modifies every cell. Across $\rho$, $u_x$, $B_y$, and $p$, mean absolute differences from ideal MHD are $2.7$--$3.4$ times smaller under the adaptive scheme than under the global correction (\eg $\Delta\rho=5.2\times10^{-3}$ vs.\ $1.5\times10^{-2}$). The adaptive run takes $3\%$ more steps ($307$ vs.\ $298$), but this is to be expected: the global correction under-predicts post-shock flow speeds in the low-density half, slightly lowering its peak signal speed, whereas the adaptive solution tracks the faster ideal-MHD flow more closely.

In the low-density right half ($x>0.5$), $v_A=3.5$ exceeds $\cBz$, so both corrections must slow the fast waves there. The global profiles lag visibly behind ideal MHD, whereas the adaptive ones stay close to it (\autoref{fig:tube}): in the undisturbed right state, whose ideal fast speed nearly fits the step budget, the adaptive rule needs only $\rA/\rho\approx0.05$, against $1.39$ under the global correction. Refining the grid from $128$ to $4096$ cells confirms that each scheme converges towards its own limit at roughly first order: differences from the restricted $4096$-cell profile fall by factors of $1.6$--$2.2$ per doubling from $128$ to $1024$ cells in $\rho$, $p$, and $B_y$, matching ideal MHD. Meanwhile, the model offset from ideal MHD approaches a nonzero asymptote; at $4096$ cells, $(\Delta\rho,\Delta p,\Delta B_y)=(0.0049,0.0083,0.010)$ for the adaptive scheme versus $(0.016,0.026,0.043)$ for the global scheme, so the adaptive solution remains $3.1$--$4.3$ times closer to ideal MHD.

We also use this test to cross-check our two implementations. With first-order reconstruction and a fixed step, \honghu{} and the \quokka{} feature branch agree to $5\times10^{-12}$ after $250$ steps in both the global and the adaptive mode; in ideal MHD with piecewise linear and parabolic reconstruction, they agree to $3\times10^{-12}$ on this shock tube and on that of \citet{Ryu95a}.

\subsection{Wave propagation beside and across a magnetised low-density region}
\label{ssec:test_pulse}

We now turn to a one-dimensional pulse test to isolate the target regime of the adaptive scheme and to test our two-inertia Riemann fluxes across a sharp jump in $\rA$. This test consists of two stages; in Stage 1, the pulse travels through dense gas while a passive, strongly magnetised cavity sets the ideal-MHD time step; in Stage 2, it crosses the contact discontinuity into the cavity, where $\rA$ jumps. On $x\in[0,3]$ with $256$ cells per unit length and outflow boundaries, a dense region ($\rho=1$, $v_A=1$, $a=0.1$ for $x<0.5$) lies in uniform thermal and magnetic pressure equilibrium beside a tenuous cavity of density $\rho_{\rm low}$ ($x>0.5$). We launch a right-going Gaussian eigenmode pulse of width $w=0.03$ and relative amplitude $10^{-6}$ from $x_0=0.15$ inside the dense gas; for an Alfv\'en pulse, $B_x=1$, $B_y=10^{-6}\exp[-(x-x_0)^2/(2w^2)]$, and $u_y=-B_y/\sqrt{\muA}$ (giving $u_y=-B_y$ in ideal MHD and under the adaptive rule). We reconstruct gas pressure in this test (\autoref{ssec:limitations}).

\begin{figure}
\centering
\includegraphics[width=\textwidth]{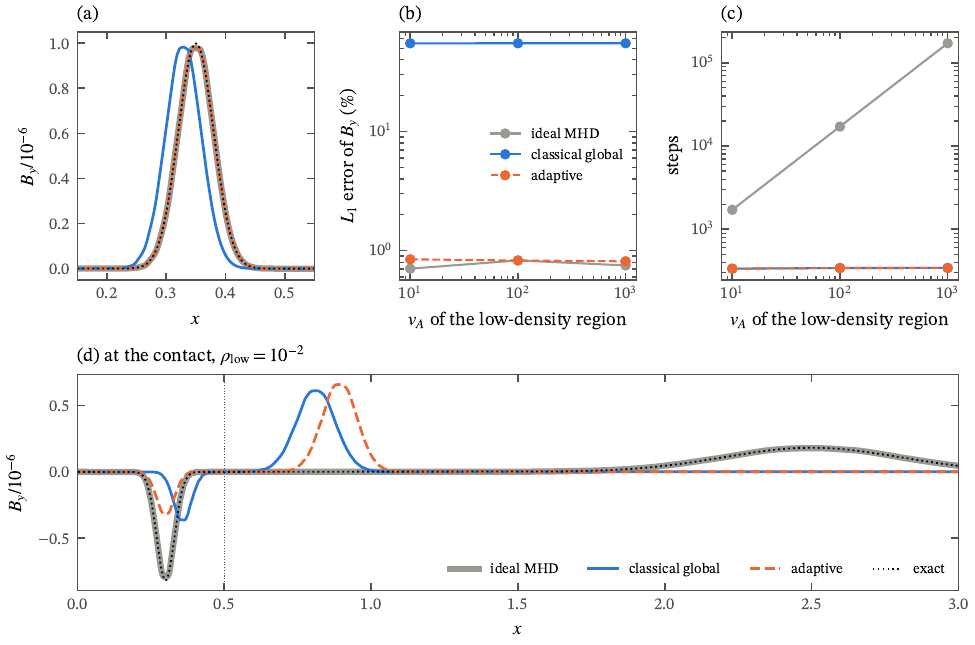}
\caption{Alfv\'en pulse propagating beside and across a magnetised low-density region at $\cBz=2$ ($256$ cells per unit length). Stage 1, prior to reaching the contact at $x=0.5$: (a) $B_y$ profile at $t=0.2$ for $\rho_{\rm low}=10^{-4}$ against the exact solution; (b) relative $L_1$ error of $B_y$ in the dense gas and (c) step count to $t=0.2$ versus cavity Alfv\'en speed (global and adaptive step counts coincide). Stage 2, after crossing the contact: (d) $B_y$ at $t=0.55$ for $\rho_{\rm low}=10^{-2}$, compared with exact ideal MHD.}
\label{fig:pulse}
\end{figure}

In Stage 1 ($t\leq0.2$), the pulse propagates purely inside the dense gas while the static cavity ($v_A=\rho_{\rm low}^{-1/2}=10$, $100$, and $1000$ for $\rho_{\rm low}=10^{-2}$, $10^{-4}$, and $10^{-6}$, respectively) restricts the ideal-MHD step (\autoref{fig:pulse}a--c). Ideal MHD requires $1716$, $17\,152$, and $171\,518$ steps to reach $t=0.2$, with relative $L_1$ error in $B_y$ varying between $0.71\%$ and $0.83\%$ across Courant numbers $0.29$--$0.31$ due to limiter clipping at the pulse extremum. Both Boris schemes reduce the step count to $337$--$344$ at $\cBz=2$ -- a speedup of $5$ to $500$ in step count. Because the adaptive rule keeps $\rA=0$ throughout the dense region while holding the passive cavity at the floor ($\rA/\rho$ up to $2.5\times10^5$), its profile in \autoref{fig:pulse}a is indistinguishable from ideal MHD (errors of $0.81\%$--$0.85\%$, at or just above the upper end of the ideal range). The global correction, by contrast, slows the wave inside the dense gas by $(1+v_A^2/\cBz^2)^{-1/2}$ and incurs a relative $L_1$ error of $55\%$.

In Stage 2, we follow the collision with the contact for $\rho_{\rm low}=10^{-2}$ and $\cBz=2$ up to $t=0.55$, once the reflected and transmitted waves have separated cleanly (\autoref{fig:pulse}d). Across the contact, $\rA/\rho$ jumps from $0$ (adaptive) or $0.25$ (global) in the dense gas to $25$ in the cavity, so $\rA$ itself jumps only in the adaptive run. Testing both Alfv\'en and fast ($\vecB\parallel\hat{\vecy}$) pulses from $128$ to $1024$ cells per unit length with both HLLD and local Lax--Friedrichs fluxes, we find excellent agreement with the exact linearised time-weighted solution: at $1024$ cells per unit length, reflected and transmitted pulse areas match the analytical values to $10^{-4}$ (peaks within $0.35\%$ and positions within $0.004$) in both modes and solvers. Relative to ideal MHD (\autoref{fig:pulse}d), both Boris runs transmit more of the wave and reflect less: the Alfv\'en $B_y$ reflection coefficient changes from $-0.818$ in ideal MHD to $-0.325$ (adaptive) and $-0.374$ (global), with the fast wave's $u_x$ reflection having equal magnitude and opposite sign. Physically, this difference is unavoidable whenever $\cBz<v_{A,\mathrm{cavity}}$, because capping the cavity Alfv\'en speed reduces the wave-impedance contrast across the interface. Finally, we repeat the Alfv\'en interaction with a uniform flow $U_0=1.5$ (on $[0,5]$, to $t=0.62$), so that the contact moves. Between a face and a moving contact, our two-inertia HLLD flux evaluates the inner Alfv\'en waves with the inertia of the upstream cell, an approximation (\aref{ssec:two_inertia_fluxes}) that the local Lax--Friedrichs flux, which has no inner waves, does not make. The two fluxes agree on the reflected and transmitted pulses to $0.3\%$, and both converge to the exact solution (pulse areas $-0.1552$ and $1.1553$ at $1024$ cells per unit length, against $-0.1555$ and $1.1555$), so the approximation costs no measurable accuracy.

\subsection{Dynamics through the corrected region: a coronal loop}
\label{ssec:test_loop}

In \autoref{ssec:test_pulse} the tenuous region sat passively at rest; in many astrophysical applications, however, magnetic stresses actively couple dense regions \textit{through} a low-density corona. To test this regime in three dimensions, we model an idealised coronal loop in a periodic $64^3$ box $[0,1]^3$ threaded by a uniform axial field $B_z=1$ at uniform gas pressure ($a=0.25$ in the dense gas). Two dense footpoint layers ($\rho=1$, $v_A=1$, half-thickness $0.1$, centred at $z=0$ and $z=0.5$) are linked by a corona of density $\rho_c$, with $\ln\rho$ varying smoothly across $\tanh$ transitions of width $0.015$. We call the layers at $z=0$ and $z=0.5$ Layer A and Layer B, and initialise Layer A with a twisting vortex around $x=y=0.5$, $u_\phi=u_0(r/r_0)\exp[(1-r^2/r_0^2)/2]$ ($u_0=0.1$, $r_0=0.1$), which launches torsional Alfv\'en waves across the corona to spin up Layer B while also driving parallel sound waves via unbalanced centrifugal force. We evolve $\rho_c=10^{-2}$ ($v_{A,c}=10$) at $\cBz=2$, $4$, $8$, and $30$, and $\rho_c=10^{-3}$ ($v_{A,c}=31.6$) at $\cBz=2$ and $4$, up to $t=1$.

All runs complete stably, and both modes take the same number of steps, about $7$ and $40$ times fewer than ideal MHD at $\cBz=2$ for $\rho_c=10^{-2}$ and $10^{-3}$. The adaptive rule leaves both footpoints in ideal MHD and corrects only the corona and the transition layers. In the peak differences from ideal MHD over $0\leq t\leq1$ in the footpoint angular momenta $L_A$ and $L_B$ and the transverse magnetic energy $E_\perp=\sum\tfrac12(B_x^2+B_y^2)$, the adaptive scheme is up to $3.6$ times closer to ideal MHD than the global correction at the same $\cBz$. The gain is moderate because angular momentum must cross the corona, where $v_{A,c}>\cBz$ forces \textit{both} schemes to apply the floor inertia $B^2/\cBz^2$; the adaptive rule therefore removes only the superfluous inertia of the footpoints. Separately, because the scalar inertia also slows field-aligned sound waves, the coronal $u_z$ differs from ideal MHD by order unity in both schemes (see \autoref{ssec:limitations}).

\begin{figure}
\centering
\includegraphics[width=\textwidth]{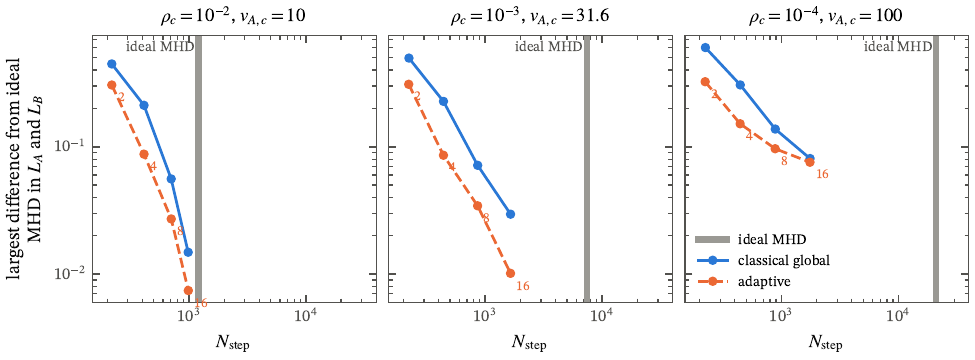}
\caption{Computational cost for a target accuracy in the $32^3$ coronal loop ($t=1$): peak difference from ideal MHD over $0\leq t\leq1$ in the footpoint angular momenta $L_A$ and $L_B$ (normalised by peak ideal values) versus total step count $N_{\rm step}$, for classical global and adaptive Boris at $\cBz=2$, $4$, $8$, and $16$ across three coronal densities $\rho_c$. Vertical lines mark the step count of ideal MHD. At $\rho_c=10^{-3}$, the adaptive scheme reaches the accuracy of the global scheme with about half the steps.}
\label{fig:loop_sweep}
\end{figure}

Even moderate accuracy gains at fixed $\cBz$ translate into large savings in steps at a target accuracy. \autoref{fig:loop_sweep} shows this for $\cBz=2$, $4$, $8$, and $16$ on a $32^3$ grid and three coronal densities, $\rho_c=10^{-2}$, $10^{-3}$, and $10^{-4}$ ($v_{A,c}=10$, $31.6$, and $100$). Once $v_{A,c}\gg\cBz$, the coronal inertia $B^2/\cBz^2$ no longer depends on $\rho_c$, so the error depends mainly on $\cBz$, while the ideal-MHD step shrinks as $\rho_c^{1/2}$; the saving against ideal MHD therefore grows as the corona thins. At $\rho_c=10^{-3}$, the adaptive scheme reaches an error of a few per cent in about a tenth of the ideal-MHD steps and half the steps of the global scheme. At $\rho_c=10^{-4}$, the two schemes meet at $\cBz=16$.

\subsection{Comparison with the sharpened global form}
\label{ssec:test_rempel}

As our final benchmark, we compare our adaptive scheme against the sharpened global formulation of \citet{Rempel17a}. In isotropic form, \citeauthor{Rempel17a} sets $\muA=\sqrt{1+(v_A/\cBz)^4}$ in every cell, which never exceeds the classical floor $1+v_A^2/\cBz^2$, and computes $\Delta t$ from the resulting signal speeds. Because $\rA/\rho\propto(v_A/\cBz)^4$ vanishes fourth-order fast where $v_A\ll\cBz$, this sharpened transition substantially suppresses artificial slowing in weakly magnetised regions compared with the classical global formula. However, because its inertia is smaller than the classical floor around $v_A\sim\cBz$, its signal speeds at rest are up to $2^{1/4}\approx1.19$ times faster, which forces shorter time steps. Our adaptive rule, by contrast, guarantees by construction that every cell carries no more inertia than under \textit{any} global form stable at the same time step.

\autoref{tab:rempel} quantifies both effects. For Stage 1 of the low-density cavity pulse ($\rho_{\rm low}=10^{-4}$), it lists the relative $L_1$ error of $B_y$ against the exact pulse in the dense region at $t=0.2$; for the Brio--Wu shock tube, the mean absolute differences from ideal MHD in $\rho$ and $B_y$ at $t=0.1$; and in parentheses, the step counts. In the pulse test, the sharpened transition cuts this error from $15.8\%$ and $55\%$ of the classical Boris down to $1.0\%$ and $8.0\%$ at $\cBz=4$ and $\cBz=2$, respectively. Our adaptive scheme, by contrast, leaves the dense gas in exact ideal MHD ($\rA=0$) and matches the ideal-MHD discretisation error ($0.82\%$ and $0.83\%$) -- $1.3$ and $10$ times smaller errors than the sharpened form at virtually the same step count. Similarly, in the Brio--Wu shock tube, our adaptive scheme stays $1.0$--$1.8$ times closer to ideal MHD than the sharpened form across $\cBz=3$, $2$, and $1$, while the sharpened form needs $7\%$--$15\%$ more steps.

\begin{table}
\caption{Errors and step counts of the classical global, sharpened global, and adaptive Boris corrections in the pulse test and the Brio--Wu shock tube.}
\label{tab:rempel}
\centering
\begin{tabular}{llccc}
\hline
problem & $\cBz$ & global & sharpened & adaptive \\
\hline
pulse, $B_y$ & 4 & 15.8\% (686) & 1.0\% (687) & 0.82\% (686) \\
             & 2 & 55\% (343) & 8.0\% (344) & 0.83\% (343) \\
Brio--Wu, $\rho$ & 3 & $1.5\times10^{-2}$ (298) & $5.4\times10^{-3}$ (343) & $5.2\times10^{-3}$ (307) \\
                 & 2 & $2.4\times10^{-2}$ (258) & $1.4\times10^{-2}$ (310) & $1.1\times10^{-2}$ (269) \\
                 & 1 & $4.6\times10^{-2}$ (173) & $4.1\times10^{-2}$ (205) & $2.6\times10^{-2}$ (191) \\
Brio--Wu, $B_y$ & 3 & $4.2\times10^{-2}$ & $2.2\times10^{-2}$ & $1.2\times10^{-2}$ \\
                & 2 & $6.4\times10^{-2}$ & $4.8\times10^{-2}$ & $2.8\times10^{-2}$ \\
                & 1 & $1.1\times10^{-1}$ & $1.0\times10^{-1}$ & $6.4\times10^{-2}$ \\
\hline
\end{tabular}
\end{table}

\section{Discussion}
\label{sec:discussion}

\subsection{Energy conservation}
\label{ssec:energy}

When $\rA(\vecx,t)$ varies smoothly in time, \autoref{eq:tw_mom} and \autoref{eq:tw_energy} are equivalent to the balance laws
\begin{align}
\partial_t[(\rho+\rA)\vecu]+\nabla\cdot\vecPi
&=\vecu\,\partial_t\rA, \label{eq:tw_momentum_source}\\
\partial_t e_B+\nabla\cdot\vecF_e
&=\frac{1}{2}u^2\,\partial_t\rA,
\label{eq:tw_energy_source}
\end{align}
whose right-hand sides record the changes in auxiliary momentum and energy that come solely from varying $\rA$ at fixed primitive state. In the discrete scheme, resetting $\rA$ by $\delta\rA$ between steps changes $(\rho+\rA)\vecu$ and $e_B$ by $\vecu\,\delta\rA$ and $\tfrac12u^2\,\delta\rA$, respectively, so that no time-weighted Boris formulation conserves the auxiliary energy $E_B=\sum(e_\mathrm{tot}+\tfrac12\rA u^2)\,\Delta V$ to machine precision once $\rA$ varies between steps; neither physical momentum $\rho\vecu$ nor physical energy $e_\mathrm{tot}$ is conserved in general when $\rA>0$. For constant $\cB$ and magnetic fields evolving on a fluid flow timescale $L/U$, the omitted force term scales as $|\vecu\,\partial_t\rA|\sim(U^2/\cB^2)B^2/L$ relative to the Lorentz-force scale $B^2/L$, so the modification is small whenever $U\ll\cB$. Under a global correction, $\rA=B^2/\cBz^2$ changes only as $\vecB$ evolves. Under our adaptive rule, however, any corrected cell below the floor also adjusts its $\rA$ whenever the global step $\Delta t$ varies, and repeated resets correlated with wave motion can drain or pump wave energy.

To quantify what step-to-step resets cost in the worst case, we evolve standing Alfv\'en and fast waves in a spatially uniform periodic medium ($\rho=1$, $B=1$, $a=0.5$, $128$ cells) over $50$ nominal floor-speed periods, measuring energy changes relative to the initial wave energy $E_w$. At the Courant step ($\cBz=2$, $1$, and $0.5$), every cell in the uniform medium has nearly the same signal speed as the cell setting $\Delta t$, so every cell sits just below the floor and its $\rA$ oscillates in phase with the wave. Over $50$ periods, the classical global scheme changes $E_B$ by at most $0.3\%$ of $E_w$ for the Alfv\'en wave (amplitude $\varepsilon=0.1$) and $0.6\%$ for the fast wave ($\varepsilon=0.01$), compared with $10^{-10}\,E_w$ in ideal MHD, whereas the adaptive scheme alters $E_B$ by up to $9.1\%$--$13\%$ and $2.6\%$--$7.9\%$, respectively. Splitting the perturbation energy above the uniform background into wave energy and heat shows that the Alfv\'en wave retains $85\%$--$91\%$ of its wave energy under the adaptive rule (with only $0.8\%$--$1.6\%$ dissipated into heat), versus $99.5\%$ in ideal MHD and global Boris; the nonlinear fast wave steepens into weak shocks and turns roughly half of its energy into heat even in ideal MHD. When other physics instead holds the step below $\Delta t_B$, the budget $S_*$ rises, and fewer cells need inertia. We repeat these runs at a fixed step of half the initial $\Delta t_B$. At $\cBz=2$ and $1$, this step is $0.56$ and $0.71$ times the step of ideal MHD, so no cell needs inertia: the adaptive runs reproduce ideal MHD to machine precision, whereas the global correction still slows the Alfv\'en wave to $89\%$ and $70\%$ of its true frequency. At $\cBz=0.5$, the step is $1.12$ times that of ideal MHD, so every cell needs inertia, but less than the floor, and its $\rA$ follows the wave with no floor to bound it. The adaptive Alfv\'en wave then keeps $87\%$ of its true frequency, against $44\%$ under the global correction, but only $31\%$ of its energy after $97$ wave periods, against $99.5\%$, while $E_B$ grows by $38\%$ of $E_w$ and the gas heats by $107\%$ of it; the fast wave keeps $39\%$ of its energy, against $95\%$ globally and $50\%$ in ideal MHD.

In spatially inhomogeneous astrophysical flows, this reset work is much smaller because $\Delta t$ is set by a localised cavity rather than a domain-filling standing wave. In the coronal loop (\autoref{ssec:test_loop}), adaptive resets shift $E_B$ by at most $0.8\%$ of the initial kinetic energy at $\rho_c=10^{-2}$ and $5\%$ at $\rho_c=10^{-3}$, $\cBz=4$ (against at most $0.11\%$ globally); conversely, in the Orszag--Tang vortex (\autoref{ssec:test_vortex}), carrying far less fictitious kinetic energy gives the adaptive scheme a $22$- to $260$-fold smaller drift in true total energy than the global correction at $\cBz\geq0.5$. In practice, a run can track this reset work by adding up, step by step, the change in $E_B$ that resetting $\rA$ causes; this costs one sum over the cells per step. Based on these tests, we recommend the adaptive scheme for general inhomogeneous flows, while recommending a global Boris scheme for long integrations dominated by domain-filling standing waves at a step longer than that of ideal MHD. Wherever other physics holds the step at or below that of ideal MHD, every cell fits within the budget, and the adaptive scheme is ideal MHD for any $\cBz$.

\subsection{Limitations}
\label{ssec:limitations}

Despite these promising results, several limitations remain:
\begin{enumerate}
\item \textit{Isotropic inertia.} Because our simplified inertia is scalar, corrected cells slow field-aligned acoustic waves and parallel flows alongside transverse magnetosonic and Alfv\'en modes, unlike the perpendicular electromagnetic inertia of \autoref{sec:intro} (\autoref{ssec:related}); in the coronal loop (\autoref{ssec:test_loop}), coronal $u_z$ therefore incurs order-unity errors at every $\cBz$ in both global and adaptive modes.
\item \textit{Scope of the stability proof.} Our proof covers first-order updates of linear perturbations about a uniform state with uniform frozen inertia: the time-weighted HLL and HLLD updates in one dimension (\autoref{ssec:courant}), and the HLL update with the source term of \citet{Powell99a} in several dimensions (\autoref{prop:hll_multid}). For our conservative update in several dimensions, which omits that term, spectral scans support the same condition (\aref{ssec:stability_scope}). Spatially varying inertia, PPM reconstruction, constrained transport, and the low-Mach and shock-blending corrections of our HLLD solver lie outside both the proof and the scans. For these, the evidence is numerical: every test of \autoref{sec:tests} runs stably, including across the jumps in $\rA$ at the edges of the corrected regions of the Orszag--Tang vortex down to $\cBz=0.01$, at the contact of the pulse test, and in the transition layers of the coronal loop.
\item \textit{Frame dependence.} Like all Boris formulations that preserve steady states in the grid frame, the time-weighted equations are not Galilean invariant: a uniform flow changes the wave speeds relative to the gas (\autoref{eq:tw_speeds}). Under the adaptive rule, the inertia of a cell also depends on its flow speed relative to the grid, and on the global time step through $S_*$ (\autoref{ssec:energy}).
\item \textit{Reconstruction at a contact where $\muA$ jumps.} At the contact of the pulse test (\autoref{ssec:test_pulse}), with $\vecB$ parallel to the contact, PPM of the specific internal energy lets a spurious flow at the contact grow by a factor of about $1.3$ per step under both Boris corrections, while ideal MHD with the same reconstruction stays clean. PPM of the gas pressure shows no such growth, so that test reconstructs the gas pressure. The cause of the growth remains to be found.
\end{enumerate}

\subsection{Relation to previous work}
\label{ssec:related}

Our time-weighted momentum equation (\autoref{eq:tw_mom}) is the isotropic counterpart of Eq.~(A8) of \citet{Rempel17a}, who adds the extra inertia in MURaM as a source term to the ideal momentum equation while evolving the plasma kinetic plus internal energy. By contrast, \citeauthor{Rempel17a} does not use the frozen-coefficient conservation form with auxiliary energy $e_\mathrm{tot}+\tfrac12\rA u^2$ or the two-inertia HLL and HLLD solvers introduced here. Unlike a prescribed spatial mask \citep{Chatterjee20a} or the spatially smooth time-dilation factors of \citet{Hopkins26a} -- which scale the time derivatives of all evolved variables together and explicitly forbid local dependence on evolved primitive states -- our scheme modifies velocity inertia alone, allows $\rA$ to jump across cell faces, and evaluates $\rA$ directly from the instantaneous state of each cell at the start of the step.

Retaining the full displacement current rather than its leading part yields the equations of semirelativistic MHD \citep{Gombosi02a, Gombosi04a}, in which the electromagnetic momentum $\boldsymbol{E}\times\vecB/\cB^2=B^2\vecu_\perp/\cB^2$ adds inertia only to motion perpendicular to $\vecB$, so that field-aligned flows and sound waves keep their ideal-MHD inertia. We adopt a simplified inertia instead, as most codes do, for two reasons. First, the additional terms of semirelativistic MHD are not needed to limit the Alfv\'en speed \citep{Rempel17a}, and simplified forms change the solution little wherever $\cB$ exceeds the Alfv\'en and flow speeds that drive the dynamics \citep{Fan17a, Rempel17a, Warnecke20a, Chen22a}; among them, the scalar form is more stable on moving backgrounds than one with off-diagonal inertia \citep{Matsumoto19a}. Second, the scalar form gives the closed-form characteristic speeds and the stability bound at every flow speed on which our adaptive rule rests. We leave an extension to semirelativistic MHD for future work.

\section{Summary}
\label{sec:summary}

The Boris correction relieves the severe Alfv\'en time-step constraint in explicit MHD by increasing plasma inertia with a reduced speed of light $\cB$, but a global cap slows waves throughout the computational domain, including dense or weakly magnetised regions where no reduction of the signal speed is needed for stability. Here we have presented an adaptive Boris correction that removes this unnecessary modification by setting the extra inertia $\rA$ in every cell to the smallest value that the explicit update supports stably at the time step of the classical global Boris correction, as the ARSA does for the reduced speed of light in radiation hydrodynamics \citep{He2026}. Two results make this possible: a Boris-corrected system that remains hyperbolic when $\rA$ varies arbitrarily in space and time, and a closed-form cellwise stability bound for the discrete update. Our main results are as follows.
\begin{enumerate}
\item Placing the extra inertia $\rA\geq0$ solely on $\partial_t\vecu$ and freezing it within each step yields a conservative update for $\rho$, $(\rho+\rA)\vecu$, $e_\mathrm{tot}+\tfrac12\rA u^2$, and $\vecB$ using the standard ideal-MHD fluxes. Unlike the conservative simplified Boris system of \citet{Matsumoto19a}, which loses hyperbolicity on moving backgrounds, our time-weighted system is symmetric hyperbolic for every physical state ($\rho,p>0$) and every $\rA\geq0$, with real closed-form characteristic speeds satisfying $(\muA\lambda-u_n)(\lambda-u_n)=c_k^2$ at all flow velocities (\autoref{sec:boris}, \aref{app:tw_hyperbolicity}).
\item A von~Neumann analysis shows that, in one dimension, the necessary and sufficient linear stability limit of first-order time-weighted HLL or HLLD updates with uniform frozen inertia (under forward Euler or SSP-RK2) is the fast-wave Courant condition $(\Delta t/\Delta x)S\leq1$ evaluated with these moving-background speeds; in two and three dimensions, a directional Courant sum of at most unity is sufficient for the time-weighted HLL update in its symmetrisable form and is supported by spectral scans for the conservative update (\autoref{ssec:courant}, \aref{app:boris_hll}, \aref{app:boris_hlld}).
\item Inverting this stability bound gives a parameter-free adaptive rule once a floor $\cBz$ is chosen (\autoref{eq:adaptive_rule}): the allowed time step $\Delta t_B$ matches the classical global correction, each cell takes the least inertia needed to fit its scalar signal speed within the step budget $S_*=C h/\Delta t$ while non-limiting cells evolve by unmodified ideal MHD, and consistent two-inertia HLL or HLLD fluxes couple cells of different inertia (\autoref{ssec:algorithm}, \aref{ssec:two_inertia_fluxes}).
\item Implemented in \honghu{} and cross-verified against a feature branch of \quokka{}, the adaptive scheme cuts errors relative to the classical global correction by factors of $2.7$--$3.4$ in the Brio--Wu shock tube at $\cBz=3$ (about $2$ at $\cBz=2$ and $1$) and up to $20$ in the Orszag--Tang vortex at the same $\cBz$ (or, effectively, number of time steps), and outperforms the sharpened global transition of \citet{Rempel17a} at equal or lower step counts. In a three-dimensional twisted coronal loop, it improves error norms by up to a factor of $3.6$ -- reaching an angular-momentum error of a few per cent in about a tenth of the ideal-MHD steps (half the global steps) when the coronal Alfv\'en speed is $32$ times that of the dense footpoints -- and beside a static magnetised cavity it reproduces ideal-MHD accuracy in $5$ to $500$ times fewer steps than ideal MHD at the step count of the global scheme (\autoref{sec:tests}).
\item Because $\rA$ follows the global step, a cell that needs less inertia than the floor changes its $\rA$ with the wave. In a standing Alfv\'en wave that fills a uniform periodic domain, the adaptive rule keeps $85\%$--$91\%$ of the wave energy over $50$ periods at the Courant step against $99.5\%$ under the global correction. However, wherever other physics holds the step at or below that of ideal MHD, the adaptive scheme is ideal MHD, while the global correction still slows the waves (\autoref{ssec:energy}).
\end{enumerate}

Our adaptive scheme can be used as a drop-in replacement for the classical global Boris correction in explicit finite-volume MHD codes: where the local fast speed reaches the floor it reduces to the classical Boris cap, where every cell already fits within the time step it reduces to unmodified ideal MHD to machine precision, and evaluating $\rA$ is a strictly local per-cell operation with no extra communication. Replacing a global Boris cap with the adaptive rule yields a substantial, essentially cost-free gain in accuracy in almost all practical applications; the only exception we found is a long integration dominated by domain-filling standing waves at a step longer than that of ideal MHD, in which the inertia varies with the waves and does not conserve their energy (\autoref{ssec:energy}). We therefore anticipate that the scheme will be widely useful in astrophysical and space-plasma simulations. 

\section*{Acknowledgements}

The author acknowledges support from the Australian Research Council through Laureate Fellowship FL220100020.

We used Claude Code (Anthropic) to implement code from the author's design and assist with mathematical derivations and proofs. The author reviewed and edited the code and the text and takes full responsibility for the content of the published article.

The \honghu{} code \citep{Honghu}, including the script \texttt{examples/boris\_paper.jl} that reproduces every numerical test and figure in this paper, is publicly available at \url{https://github.com/chongchonghe/Honghu.jl}. The \quokka{} feature branch is publicly available at \url{https://github.com/quokka-astro/quokka/tree/feature/adaptive-boris-correction}.

\clearpage
\bibliographystyle{mnras}
\bibliography{refs}

\appendix
\section{Hyperbolicity of the time-weighted equations}
\label{app:tw_hyperbolicity}

Symmetric hyperbolicity of the time-weighted system follows directly from placing the extra inertia on the velocity time derivative alone. In one dimension with constant $B_n$, we write the system in primitive variables $\mathbf{v}=(p,\vecu,\vecB_\perp,s)$, where $s$ is the specific entropy, as $\mathsf{S}_0\partial_t\mathbf{v}+\mathsf{S}_1\partial_n\mathbf{v}=0$, with
\begin{equation}
\mathsf{S}_0=\operatorname{diag}\left(\frac{1}{\gamma p},\ (\rho+\rA)\tenI_3,\ \tenI_2,\ 1\right).
\label{eq:tw_symmetrizer}
\end{equation}
Here $\mathsf{S}_1$ is the symmetric spatial matrix of ideal MHD, and $\mathsf{S}_0$ is symmetric positive definite whenever $\rho>0$, $p>0$, and $\rA\geq0$; the time-weighted system is therefore symmetric hyperbolic under these conditions. In particular, $\mathsf S_0^{-1}\mathsf S_1$ is similar to the real symmetric matrix $\mathsf S_0^{-1/2}\mathsf S_1\mathsf S_0^{-1/2}$, so its eigenvalues are real and its eigenvectors form a complete basis even when wave speeds coincide. These eigenvalues are the entropy speed $u_n$ and the roots of \autoref{eq:tw_speeds}, whose discriminants are nonnegative at every bulk velocity. For smooth coefficients and physical states bounded away from zero density and pressure, $\mathsf{S}_0$ defines a positive perturbation energy that bounds perturbation growth.

\section{Time-weighted HLL: amplification analysis and stability}
\label{app:boris_hll}

This appendix proves the HLL stability boundary stated in \autoref{ssec:courant} for a uniform frozen coefficient and the time-weighted energy closure.

\subsection{The HLL amplification factor}
\label{ssec:hll_amplification}

We linearise about a uniform state with uniform $\rA$, take propagation along $x$ with constant $B_x$, and work with the seven-component conserved state $\mathbf{Q}$ of \autoref{eq:stability_state}. Let $\mathbf{F}$ be the corresponding ideal-MHD flux along $x$ (including induction), and let $\mathsf{A}=\partial\mathbf{F}/\partial\mathbf{Q}$ at fixed $\rA$ and $B_x$. For piecewise constant states, the HLL flux with $S_L\leq0\leq S_R$ is
\begin{equation}
\mathbf{F}_{j+1/2}^{\rm HLL}
=\frac{S_R\mathbf{F}_j-S_L\mathbf{F}_{j+1}
+S_LS_R(\mathbf{Q}_{j+1}-\mathbf{Q}_j)}{S_R-S_L}.
\label{eq:hll_flux_uniform}
\end{equation}
This is the HLL construction also used for the Boris equations by \citet[][Sect.~3.1]{Matsumoto19a}. We choose the speeds to enclose every characteristic; the cases $S_L=0$ and $S_R=0$ give the fully upwind fluxes.

For a Fourier perturbation $\delta\mathbf{Q}_j\propto\exp(ij\theta)$, one forward Euler step has amplification matrix
\begin{align}
\mathsf{G}_{\rm FE}(\theta)
&=\tenI-\nu\left[i\sin\theta\,\mathsf{A}
+(1-\cos\theta)\,\mathsf{D}\right], \nonumber\\
\mathsf{D}
&=\frac{(S_R+S_L)\mathsf{A}-2S_LS_R\tenI}{S_R-S_L},
\qquad \nu\equiv\frac{\Delta t}{\Delta x}.
\label{eq:hll_symbol}
\end{align}
The numerical viscosity $\mathsf{D}$ is a polynomial in $\mathsf{A}$, so the two matrices share the same characteristic modes. A mode of speed $\lambda$ therefore has the scalar amplification factor
\begin{align}
g_{\rm FE}(\theta)&=1-\chi(1-\cos\theta)-i\kappa\sin\theta, \nonumber\\
\kappa&=\nu\lambda,\qquad \chi=\nu d(\lambda),\qquad
d(\lambda)=\frac{(S_R+S_L)\lambda-2S_LS_R}{S_R-S_L}.
\label{eq:hll_scalar_amplification}
\end{align}
Writing $y=1-\cos\theta\in[0,2]$ gives
\begin{equation}
|g_{\rm FE}|^2-1
=2y(\kappa^2-\chi)+y^2(\chi^2-\kappa^2).
\label{eq:hll_modulus}
\end{equation}
The requirement $|g_{\rm FE}|\leq1$ at every phase is equivalent to
\begin{equation}
\kappa^2\leq\chi\leq1.
\label{eq:hll_scalar_condition}
\end{equation}
The first inequality follows from the limit $y\to0$, and $y=2$ requires $0\leq\chi\leq1$; these endpoint conditions are also sufficient because $(|g_{\rm FE}|^2-1)/y$ is linear in $y$.

\subsection{The HLL stability boundary}

For $\lambda\in[S_L,S_R]$, $d(\lambda)$ is the chord joining $(S_L,|S_L|)$ and $(S_R,S_R)$, and hence
\begin{equation}
|\lambda|\leq d(\lambda)\leq\max(-S_L,S_R).
\label{eq:hll_viscosity_bound}
\end{equation}
This converts the modal condition into a Courant condition.

\begin{prop}[Linear stability boundary]
\label{prop:hll_boundary}
Consider the one-dimensional time-weighted Boris system, linearised about a uniform state with uniform frozen $\rA$, and discretised with piecewise constant HLL fluxes. With the exact outer speeds
\begin{equation}
S_L=\min(0,\lambda_f^-),\qquad
S_R=\max(0,\lambda_f^+),
\end{equation}
forward Euler and SSP-RK2 have the same necessary and sufficient von~Neumann stability condition, \autoref{eq:boris_cfl_boundary}, with $S=\max(|\lambda_f^-|,|\lambda_f^+|)$.
For enclosing speed estimates wider than the exact fan, $\nu\max(-S_L,S_R)\leq1$ remains sufficient.
\end{prop}

\begin{proof}
Under the stated Courant condition, \autoref{eq:hll_viscosity_bound} gives $|\kappa|\leq\chi\leq1$, and thus $\kappa^2\leq\chi$, so forward Euler is stable. For exact outer speeds, a fastest characteristic lies at an endpoint of the fan and has $d(\lambda)=|\lambda|=S$. At the grid-scale phase $\theta=\pi$, its amplification is $1-2\nu S$, whose modulus exceeds unity if $\nu S>1$. The condition is therefore necessary as well.

SSP-RK2 is a convex combination of the initial state and two forward Euler steps \citep{Gottlieb01a}. For this linear problem its amplification is
\begin{equation}
g_{\rm RK2}(\theta)=\frac{1}{2}\left[1+g_{\rm FE}(\theta)^2\right].
\end{equation}
It has modulus at most unity whenever $|g_{\rm FE}|\leq1$. For the fastest mode at $\theta=\pi$, it equals $1-2\nu S+2(\nu S)^2$, which exceeds unity for $\nu S>1$. SSP-RK2 therefore has the same boundary.
\end{proof}

The mode that sets the boundary is the checkerboard perturbation of the fastest characteristic, \textit{not} an additional instability at a particular ratio of flow speed to $\cB$. For wider enclosing fans, the exact modal boundary is $\nu\max_\lambda d(\lambda)\leq1$; replacing this maximum by $\max(-S_L,S_R)$ can be conservative.

Enclosing the true characteristic speeds is essential. To see why, consider $u_n=1$, $c_f=3$, and $\muA=10$ in consistent units: \autoref{eq:tw_speeds} gives $\lambda_f^-=-0.5$ and $\lambda_f^+=1.6$, whereas $u_n-c_f/\sqrt{\muA}\simeq0.051$ is positive. Using the latter as the left speed makes HLL select the fully right-going flux even though a characteristic travels left; for that characteristic, the numerical viscosity becomes $d(\lambda)=\lambda<0$, so the checkerboard grows at every positive time step, and no reduction of the Courant number can repair a wave fan that excludes an upstream characteristic.

\subsection{Numerical checks}

For HLL, Fourier scans of the full amplification matrix across $200$ random moving states per integrator (spanning $v_A/\cB\in[0.1,10^{1.5}]$ and $|\vecu|/\cB\leq3$) reproduce \autoref{eq:boris_cfl_boundary}, giving $\nu S=1.0000$ for both forward Euler and SSP-RK2. With the estimate $u_n\pm c_f/\sqrt{\muA}$, $10$ of the $200$ states instead have no stable positive time step; this confirms that the failure comes from an incorrectly bounded Riemann fan rather than a Courant violation.

\subsection{Several dimensions}
\label{ssec:stability_scope}

In an unsplit update in $D$ dimensions, a Fourier mode has a phase change $\theta_d$ per cell in each direction, and the forward Euler amplification matrix is the sum of the directional terms of \autoref{eq:hll_symbol},
\begin{equation}
\mathsf{G}_{\rm FE}=\tenI-\sum_{d=1}^{D}\nu_d\mathsf{M}_d,\qquad
\mathsf{M}_d=i\sin\theta_d\,\mathsf{A}_d+(1-\cos\theta_d)\,\mathsf{D}_d,\qquad
\nu_d\equiv\frac{\Delta t}{\Delta x_d},
\label{eq:hll_symbol_md}
\end{equation}
where $\mathsf{A}_d$ and $\mathsf{D}_d$ are the Jacobian and the numerical viscosity of direction $d$, now for the eight conserved variables including all three field components. The Jacobians of different directions do not commute, so the eigenvalues of $\mathsf{G}_{\rm FE}$ are not sums of directional eigenvalues, and the scalar argument of \autoref{eq:hll_scalar_amplification} does not apply. Norms, however, are subadditive, and the argument goes through in the energy norm of a common symmetriser. Ideal MHD in several dimensions admits one only with the source term $-(\nabla\cdot\vecB)(0,\vecB,\vecu\cdot\vecB,\vecu)$ of \citet{Powell99a}, which vanishes for divergence-free fields and gives the divergence mode the speed $u_d$.

\begin{prop}[Directional-sum condition]
\label{prop:hll_multid}
Linearise the time-weighted Boris system in $D$ dimensions about a uniform state with uniform frozen $\rA$, including the source term of \citet{Powell99a}, and discretise it with the unsplit piecewise constant HLL flux of \autoref{prop:hll_boundary} in every direction. Then forward Euler and SSP-RK2 are stable in the energy norm of the symmetriser whenever $\Delta t\sum_dS_d/\Delta x_d\leq1$ (\autoref{eq:multid_cfl_tested}), where $S_d$ is the largest characteristic speed in direction $d$. On a background at rest this condition is also necessary.
\end{prop}

\begin{proof}
Let $\mathsf{H}$ be the symmetriser of \autoref{eq:tw_symmetrizer}, extended to all three field components and transformed to the conserved variables. With the source term, $\mathsf{H}\mathsf{A}_d$ is symmetric for every $d$, so each $\mathsf{A}_d$ is self-adjoint in the inner product $\langle\mathbf{x},\mathbf{y}\rangle_{\mathsf{H}}=\mathbf{x}^\dagger\mathsf{H}\mathbf{y}$, with its eigenvalues, including the divergence speed $u_d$, in $[S_{L,d},S_{R,d}]$. With $w_d=\nu_dS_d/\sum_j\nu_jS_j$,
\begin{equation}
\mathsf{G}_{\rm FE}=\sum_dw_d\,\mathsf{G}_d,\qquad
\mathsf{G}_d=\tenI-\frac{\nu_d}{w_d}\mathsf{M}_d,
\end{equation}
where $\mathsf{G}_d$ is a one-dimensional update in direction $d$ at the Courant number $(\nu_d/w_d)S_d=\sum_j\nu_jS_j\leq1$. Because $\mathsf{D}_d$ is a polynomial in $\mathsf{A}_d$, so is $\mathsf{G}_d$; it is therefore normal in the $\mathsf{H}$ inner product, and its norm equals its spectral radius, which is at most unity by Eqs.~\eqref{eq:hll_viscosity_bound} and \eqref{eq:hll_scalar_condition}. Hence $\|\mathsf{G}_{\rm FE}\|_{\mathsf{H}}\leq\sum_dw_d\|\mathsf{G}_d\|_{\mathsf{H}}\leq1$, and SSP-RK2, a convex combination of forward Euler steps, inherits the bound. On a background at rest $S_{L,d}=-S_{R,d}$, so that $\mathsf{D}_d=S_d\tenI$, and the checkerboard $\theta_d=\pi$ in every direction gives $\mathsf{G}_{\rm FE}=(1-2\sum_d\nu_dS_d)\tenI$, which leaves the unit disc once $\sum_d\nu_dS_d>1$.
\end{proof}

For the conservative update without the source term, spectral scans find no eigenvalue outside the unit circle under \autoref{eq:multid_cfl_tested}: across $40$ two-dimensional and $10$ three-dimensional random states per integrator, the smallest value of the left-hand side at which an eigenvalue leaves the unit circle ranges from $1.0001$ to $1.20$, so the condition is sufficient in every scanned state and nearly sharp in some. Because omitting the source term leaves the normal-field column of $\mathsf{A}_d$ uncancelled, $\mathsf{H}\mathsf{A}_d$ is asymmetric and no common energy norm exists; for a non-normal update, spectral radii are necessary rather than sufficient for stability, and neither \autoref{prop:hll_multid} nor these scans cover the production update with constrained transport.

\section{Time-weighted HLLD: construction, stability, and two-inertia fluxes}
\label{app:boris_hlld}

\subsection{Flux construction and stability boundary}
\label{ssec:boris_hlld}

HLLD resolves the contact and Alfv\'en waves inside the outer fast-wave fan \citep{Miyoshi05a}. Its viscosity generally does not commute with the physical Jacobian, so the scalar HLL proof does not apply. We instead linearise the five-wave construction for the conserved state in \autoref{eq:stability_state}, including its additional kinetic energy; this gives a time-weighted Boris extension of HLLD, distinct from the solver of \citet{Matsumoto19a}, which uses a different energy equation.

To specify the flux, we write $p_T=p+B^2/2$ and, for side $\alpha=L,R$, set
\begin{align}
C_\alpha&=\rho_\alpha(S_\alpha-u_{n,\alpha})+\rho_A S_\alpha,\nonumber\\
S_M&=\frac{C_Ru_{n,R}-C_Lu_{n,L}-p_{T,R}+p_{T,L}}{C_R-C_L},\nonumber\\
p_T^*&=p_{T,L}+C_L(S_M-u_{n,L}),\qquad
\rho_\alpha^*=\rho_\alpha\frac{S_\alpha-u_{n,\alpha}}{S_\alpha-S_M}.
\label{eq:tw_hlld_contact}
\end{align}
The outer speeds reduce to the exact $\lambda_f^\pm$ at equal states. The two inner speeds are the left and right roots, respectively, of
\begin{equation}
\bigl[(\rho_\alpha^*+\rho_A)S_\alpha^*-\rho_\alpha^*S_M\bigr]
(S_\alpha^*-S_M)=B_n^2.
\label{eq:tw_hlld_inner}
\end{equation}
The intermediate states and fluxes obey the usual HLLD Rankine--Hugoniot construction with $\mathbf Q$, holding $\rA$ fixed throughout the fan. In particular, their energy is $e_B$, and the physical energy in the ideal energy flux is $e_B-\rho_A|\vecu|^2/2$. Note that \autoref{prop:boris_hlld} applies to this five-wave HLLD flux without the low-Mach star-pressure fix, the shock blend, or the fallbacks of the production solver \citep{Minoshima21a}; at a regular uniform state, the blend with the shock-sensor weight $\theta_{\rm s}$ departs from the HLLD flux by $(1-\theta_{\rm s})$ times the HLLD--HLL flux difference, both $O(\epsilon)$, so it alters the flux only at $O(\epsilon^2)$. The continuous limiting flux is used when waves coincide.

\begin{prop}[Time-weighted HLLD boundary]
\label{prop:boris_hlld}
For an ideal gas with $\gamma>1$, linearise the time-weighted Boris system about a uniform state with $\rho,p>0$, uniform frozen $\rho_A\geq0$, and constant $B_n$. Use the HLLD flux just specified, including induction, with piecewise constant reconstruction. Then forward Euler and SSP-RK2 have the same necessary and sufficient one-dimensional von~Neumann condition as the HLL flux, \autoref{eq:boris_cfl_boundary}, with the fast-wave speed $S$ of \autoref{eq:boris_max_signal}.
\end{prop}

\textit{Outline of the proof.} \aref{app:hlld_full} gives the full linearisation; we outline it here. In wave coordinates that symmetrise the ideal-MHD Jacobian, with the velocity perturbations scaled by $\sqrt{\muA}$, the magnetosonic perturbations split into a fast and a slow pair, each with the wave matrix
\begin{equation}
\mathsf A_k=\begin{pmatrix}u_n&k/\sqrt{\muA}\\k/\sqrt{\muA}&u_n/\muA\end{pmatrix},\qquad k=c_f,c_s,
\end{equation}
whose eigenvalues obey \autoref{eq:tw_speeds}; the out-of-plane pair has the same form with $k=|B_n|/\sqrt\rho$, and the entropy mode is advected at $u_n$. The linearised HLLD viscosity is block upper triangular in these coordinates. Its outer jumps are exact fast eigenvectors, and its contact and inner waves resolve the entropy and out-of-plane modes, so these three receive the exact upwind viscosities $|\lambda_f^\pm|$, $|u_n|$, and $|\lambda_a^\pm|$. The slow block is not invariant, but its amplification matrix is the compression $\mathsf W^T\mathsf G\mathsf W$, with $\mathsf W^T\mathsf W=\tenI_2$, of the normal upwind amplification matrix $\mathsf G$ of a contact at $u_n$ and an Alfv\'en pair; it is therefore contractive whenever $\nu\max(|u_n|,|\lambda_a^\pm|)\leq1$, which the Courant condition implies. The coupling of slow into fast components cannot form a neutral Jordan block, so the full symbol is power bounded, and degenerate fields and sonic states follow as limits. Necessity follows as for HLL: the fastest resolved wave has the checkerboard factor $1-2\nu S$, and $1-2\nu S+2(\nu S)^2$ under SSP-RK2, whose amplification $\tfrac12(\tenI+\mathsf G_{\rm FE}^2)$ also inherits sufficiency.

As a numerical check, differentiating the nonlinear flux across $330$ states -- with inertia factors from $1$ to $10^4$, including sonic flows, parallel fields, and a vanishing normal field -- reproduces these blocks to a relative residual of $1.1\times10^{-7}$, and Fourier scans at Courant numbers $0.999$ and $1.001$ confirm the boundary for both integrators. Because the proof uses the Boris wave matrices on the moving background directly, without the Galilean shift of the ideal-MHD proof, this flux has no additional linear instability at a fixed ratio $|u_n|/\cB$: the sole restriction is the fast-wave Courant number.

\subsection{Two-inertia HLL and HLLD fluxes}
\label{ssec:two_inertia_fluxes}

At a cell face where the frozen inertia differs between the left and right cells ($\rho_{A,L}\neq\rho_{A,R}$), both the HLL and HLLD solvers keep each side's own coefficient in its auxiliary conserved state $\mathbf{Q}_\alpha$ of \autoref{eq:stability_state} and in its outer fast-wave estimates:
\begin{equation}
S_L=\min(0,\lambda^-_{f,L},\lambda^-_{f,R}),\qquad
S_R=\max(0,\lambda^+_{f,L},\lambda^+_{f,R}),
\label{eq:adaptive_face_speeds}
\end{equation}
where $\lambda^\pm_{f,\alpha}$ are evaluated from \autoref{eq:tw_speeds} using side $\alpha$'s physical state and frozen $\rho_{A,\alpha}$. At faces where $\rho_{A,L}=\rho_{A,R}=0$, both codes use the bounds of the ideal HLL and HLLD solvers instead, $\min(u_{n,L},u_{n,R})-\max(c_{f,L},c_{f,R})$ and $\max(u_{n,L},u_{n,R})+\max(c_{f,L},c_{f,R})$ \citep[][Sect.~2.2]{Kriel26a}, which keeps ideal MHD bitwise unchanged (\autoref{ssec:implementation}); the flux at a face thus jumps slightly in the step in which one of its two cells first takes $\rA>0$.

\paragraph{Two-inertia HLL.} Approximating the Riemann fan $[S_L t, S_R t]$ by a single physical star state $(\rho_*,\vecu_*,e_*,\vecB_{\perp,*})$, where $e_*$ is the physical total energy density, yields two auxiliary star states $\mathbf{Q}_{*L}$ and $\mathbf{Q}_{*R}$ carrying $\rho_{A,L}$ and $\rho_{A,R}$, respectively. Integral conservation over the fan gives
\begin{align}
S_R\mathbf{Q}_{*R}-S_L\mathbf{Q}_{*L}
&=\mathbf{R},\qquad
\mathbf{R}\equiv S_R\mathbf{Q}_R-S_L\mathbf{Q}_L
-(\mathbf{F}_R-\mathbf{F}_L), \nonumber\\
I_A&\equiv S_R\rho_{A,R}-S_L\rho_{A,L}.
\label{eq:adaptive_hll_balance}
\end{align}
Solving the mass, momentum, energy, and induction components yields
\begin{align}
\rho_*&=\frac{R_\rho}{S_R-S_L},\qquad
\vecu_* =\frac{\mathbf{R}_m}{(S_R-S_L)\rho_*+I_A}, \nonumber\\
e_*&=\frac{R_e-\tfrac12 I_A u_*^2}{S_R-S_L},\qquad
\vecB_{\perp,*}=\frac{\mathbf{R}_{B_\perp}}{S_R-S_L}.
\label{eq:adaptive_hll_star}
\end{align}
With $\mathbf{Q}_{*\alpha}=(\rho_*,(\rho_*+\rho_{A,\alpha})\vecu_*,e_*+\tfrac12\rho_{A,\alpha}u_*^2,\vecB_{\perp,*})^T$ on side $\alpha$, the common face flux is
\begin{equation}
\mathbf{F}_*
=\mathbf{F}_L+S_L(\mathbf{Q}_{*L}-\mathbf{Q}_L)
=\mathbf{F}_R+S_R(\mathbf{Q}_{*R}-\mathbf{Q}_R).
\label{eq:adaptive_hll_flux}
\end{equation}
For $\rho_{A,L}=\rho_{A,R}$ this expression reduces to the ordinary single-inertia HLL flux, and for any uniform physical state it recovers $(\rho_*,\vecu_*,e_*,\vecB_{\perp,*})=(\rho,\vecu,e_\mathrm{tot},\vecB_\perp)$ and $\mathbf{F}_*=\mathbf{F}_L=\mathbf{F}_R$ regardless of $\rho_{A,L}$ and $\rho_{A,R}$. The construction does not by itself guarantee positivity of the star state or stability at an arbitrary inertia jump.

\paragraph{Two-inertia HLLD.} The production HLLD solver applies the same side-indexed construction across its five-wave fan. With the outer speeds of \autoref{eq:adaptive_face_speeds}, replacing $\rho_A$ by $\rho_{A,\alpha}$ in Eqs.~\eqref{eq:tw_hlld_contact} and \eqref{eq:tw_hlld_inner} gives $C_\alpha$, $S_M$, $\rho^*_\alpha$, and the inner speeds $S^*_\alpha$ on side $\alpha$. The transverse star states are those of \citet{Miyoshi05a} with $\rho_\alpha(S_\alpha-u_{n,\alpha})$ replaced by $C_\alpha$, and the double-star states use $K_\alpha=\rho^*_\alpha(S^*_\alpha-S_M)+\rho_{A,\alpha}S^*_\alpha$, which reduces to $\pm\sqrt{\rho^*_\alpha}\,|B_n|$ for $\alpha=R,L$ in ideal MHD. The extra inertia enters the auxiliary energies of these states, with $\vecu^*_\alpha=(S_M,\vecu^*_{t,\alpha})$ and $\vecu^{**}=(S_M,\vecu^{**}_t)$, through
\begin{align}
(S_\alpha-S_M)\,e^*_{B,\alpha}&=S_\alpha e_{B,\alpha}-u_{n,\alpha}(e_\alpha+p_{T,\alpha})+p_T^*S_M
+B_n(\vecu_\alpha\cdot\vecB_\alpha-\vecu^*_\alpha\cdot\vecB^*_\alpha)-\tfrac12\rho_{A,\alpha}S_M|\vecu^*_\alpha|^2,\nonumber\\
e^{**}_{B,\alpha}&=e^*_{B,\alpha}-\frac{\tfrac12\rho_{A,\alpha}S_M\bigl(|\vecu^{**}|^2-|\vecu^*_\alpha|^2\bigr)
+B_n\bigl(\vecu^{**}_t\cdot\vecB^{**}_t-\vecu^*_{t,\alpha}\cdot\vecB^*_{t,\alpha}\bigr)}{S^*_\alpha-S_M},
\end{align}
where $e_\alpha\equiv e_{\mathrm{tot},\alpha}$ and $e_{B,\alpha}=e_\alpha+\tfrac12\rho_{A,\alpha}|\vecu_\alpha|^2$. The star total pressure includes the low-Mach factor of \citet[][Eqs.~14--16]{Minoshima21a}, and the solver falls back to and blends with the two-inertia HLL flux of \autoref{eq:adaptive_hll_flux} as in \citet[][Eq.~10]{Minoshima21a}; \aref{app:hlld_full} lists all formulas. For a uniform physical state this returns the exact ideal flux for any $(\rho_{A,L},\rho_{A,R})$, and for $\rho_{A,L}=\rho_{A,R}=0$ it coincides with the ideal HLLD solver of \citet{Miyoshi05a} and \citet{Minoshima21a}.

At a jump in inertia, assigning $\rho_{A,\alpha}$ to all waves on side $\alpha$ places the inertia jump at the contact wave $S_M$ rather than at the cell face. When $S_M\neq0$, intermediate states between the face and the contact keep the inertia of the upstream cell, so an inner Alfv\'en wave that has crossed a moving contact is evaluated with the inertia of the side from which it originated; in the moving-contact test of \autoref{ssec:test_pulse}, this approximation introduces no measurable error relative to local Lax--Friedrichs (which resolves no inner waves). \autoref{prop:boris_hlld} covers only the uniform-inertia limit of this construction.

\section{The flow-speed limit of the schemes of Matsumoto et al.}
\label{app:mmt19}

\citet{Matsumoto19a} found their Boris-HLL and Boris-HLLD schemes stable for fast magnetosonic waves across $\vecB$ only for $|u_0|\lesssim0.5\,\cB$ at $v_A\lesssim\cB$, and at $v_A\gtrsim\cB$ only for $|u_0|\lesssim0.35$--$0.55\,\cB$ (Boris-HLL) and $|u_0|\lesssim(0.6\text{--}1)\,\cB$ (Boris-HLLD) (their Fig.~4), and attributed the instability to their governing equations because both solvers fail. Two causes are possible: the equations may lose hyperbolicity, or the discretisation may be unstable even where the equations remain hyperbolic. We separate them in the geometry of their Fig.~4, with $\boldsymbol{k}$ and the flow along $x$, $\vecB$ along $y$, and $\gamma=5/3$.

Linearised about a uniform background, their conservative system with the state of \autoref{eq:boris_state} reads $\mathsf{T}\,\partial_t\delta\mathbf{w}+\mathsf{J}\,\partial_x\delta\mathbf{w}=0$ in the primitive variables $\mathbf{w}=(\rho,\vecu,p,\vecB_\perp)$, with $\mathsf{T}=\partial\matU_B/\partial\mathbf{w}$ and $\mathsf{J}=\partial\mathbf{F}/\partial\mathbf{w}$, and its characteristic speeds are the eigenvalues of $\mathsf{T}^{-1}\mathsf{J}$. Their Boris-HLL flux bounds the Riemann fan by
\begin{equation}
S_L=\min\left(u-c^B_f,\ \lambda_A^-,\ 0\right),\qquad
S_R=\max\left(u+c^B_f,\ \lambda_A^+,\ 0\right),
\label{eq:mmt_fan}
\end{equation}
where $c^B_f=\gamma_Ac_f$ is the reduced fast speed at rest (\autoref{eq:boris_static_speeds}), replaced by the classical $c_f$ where $c_f\leq\cB$, and $\lambda_A^\pm$ are their Alfv\'en speeds; their step is $\Delta t=C\Delta x/(|u|+\gamma_Ac_f)$ with $C=0.7$ (their Eq.~56). Linearising the HLL flux and inserting a Fourier mode $\delta\mathbf{w}_j\propto e^{ij\theta}$ gives the operator
\begin{equation}
\mathsf{L}(\theta)=-\nu\,\mathsf{T}^{-1}\,
\frac{S_R\mathsf{J}-S_L\mathsf{J}e^{i\theta}+S_RS_L\mathsf{T}\left(e^{i\theta}-1\right)}{S_R-S_L}
\left(1-e^{-i\theta}\right),
\label{eq:mmt_symbol}
\end{equation}
with $\nu=\Delta t/\Delta x$, and the amplification matrices $\mathsf{I}+\mathsf{L}$ for forward Euler and $\mathsf{I}+\mathsf{L}+\mathsf{L}^2/2$ for SSP-RK2. \citeauthor{Matsumoto19a} report that first-order reconstruction gives the same stable regions as MUSCL, so we analyse this first-order update; we do not model the details of their second-order predictor--corrector integrator.

\begin{table}
\caption{Smallest flow speeds at which the equations of \citet{Matsumoto19a} lose hyperbolicity and their Boris-HLL update becomes unstable.}
\label{tab:mmt19}
\centering
\begin{tabular}{ccccc}
\hline
$v_A/\cB$ & $a/\cB$ & equations & FE & SSP-RK2 \\
\hline
0.1 & 0.13 & 0.52 & -- & -- \\
0.5 & 0.13 & 0.64 & -- & -- \\
1 & 0.13 & 1.02 & 0.39 & 0.51 \\
2 & 0.13 & -- & 0.31 & 0.54 \\
3 & 0.13 & -- & 0.29 & 0.55 \\
3 & 1 & -- & 0.30 & 0.58 \\
3 & 2 & -- & 0.35 & 0.66 \\
3 & 3 & -- & 0.41 & 0.77 \\
\hline
\end{tabular}
\end{table}

\autoref{tab:mmt19} separates the two causes. For the perpendicular fast wave of their Fig.~4 at $C=0.7$, it lists the smallest flow speed $u_0/\cB$ at which their characteristic speeds become complex (`equations') and at which their first-order update, with the outer speeds of \autoref{eq:mmt_fan}, amplifies some wavenumber under forward Euler (`FE') or SSP-RK2; a dash means no instability up to $u_0=2\,\cB$, or up to the onset of complex speeds where that comes first. For weak fields, their equations lose hyperbolicity at $u_0=0.52\,\cB$ ($v_A=0.1\,\cB$) and $0.64\,\cB$ ($v_A=0.5\,\cB$), and their update is stable wherever the equations are hyperbolic; this is their weak-field boundary near $0.5\,\cB$. For $v_A\geq\cB$, their update becomes unstable from $u_0=0.29$--$0.41\,\cB$ with forward Euler and $0.51$--$0.77\,\cB$ with SSP-RK2, rising with $a/\cB$, while their equations stay hyperbolic up to $u_0=1.02\,\cB$ at $v_A=\cB$ and up to at least $u_0=2\,\cB$ for $v_A\geq2\,\cB$; these two ranges bracket the Boris-HLL boundary of their Fig.~4 at $v_A=3\,\cB$, about $0.35$--$0.55\,\cB$, which also rises with $a/\cB$. Their step is never too long: it satisfies $\nu\max|\lambda|\leq1$ for the true speeds $\lambda$ in every case. Their outer speeds, however, miss the true speeds at every flow speed we scanned ($u_0\geq0.01\,\cB$ for $v_A\geq\cB$), because the static speed $\gamma_Ac_f$ shifted by $u$ is not a characteristic speed on a moving background (\autoref{sec:boris}). Replacing only $S_L$ and $S_R$ by the extreme true speeds, with the same step, makes the update stable in every case of \autoref{tab:mmt19}, up to $u_0=2\,\cB$ or the onset of complex speeds. At strong fields, the instability therefore comes from the outer wave speeds of the Riemann solver rather than from the equations, which also explains why Boris-HLL and Boris-HLLD fail together, since they share these outer speeds (though we have not analysed Boris-HLLD itself). Our time-weighted fluxes, by contrast, avoid both causes: the time-weighted system is hyperbolic at every flow speed (\aref{app:tw_hyperbolicity}), and our outer speeds are the true fast speeds of \autoref{eq:boris_outer_speeds}, as \aref{app:boris_hll} shows is necessary.

\section{Time-weighted HLLD: full proof and production flux}
\label{app:hlld_full}

This appendix proves \autoref{prop:boris_hlld} in full and lists every formula of the production two-inertia HLLD flux.

\subsection{Proof of the stability boundary}
\label{ssec:hlld_proof}

\begin{proof}
The linearised flux derived below has a block upper triangular form. Its five resolved modes have the exact upwind viscosities $|\lambda_f^\pm|$, $|\lambda_a^\pm|$, and $|u_n|$, with the Boris characteristics of \autoref{eq:tw_speeds}. For the two-dimensional slow quotient, set $u=u_n$, $g=\muA$, $b=|B_n|/\sqrt\rho$, $s=c_s$ (the ideal slow magnetosonic speed), and $r=a/c_f\in[0,1]$, which equals $s/b$ when $b>0$. Define
\begin{equation}
\mathsf A_b=\begin{pmatrix}u&b/\sqrt g\\b/\sqrt g&u/g\end{pmatrix},\qquad
\mathsf W=\begin{pmatrix}\sqrt{1-r^2}&0\\r&0\\0&1\end{pmatrix},\qquad
\mathsf W^T\mathsf W=\tenI_2.
\label{eq:tw_hlld_lift}
\end{equation}
With $y=1-\cos\theta$ and $z=\sin\theta$, the slow amplification matrix is exactly
\begin{equation}
\mathsf G_s=\mathsf W^T
\operatorname{diag}\!\left(
1-\nu(y|u|+izu),\;
\tenI_2-\nu[y|\mathsf A_b|+iz\mathsf A_b]
\right)\mathsf W,
\label{eq:tw_hlld_compression}
\end{equation}
where the absolute value of a real symmetric matrix is formed by taking the absolute values of its eigenvalues. The matrix inside this compression is a normal upwind amplification matrix and is contractive whenever $\nu\max(|u|,|\lambda_a^-|,|\lambda_a^+|)\leq1$; its compression is also contractive because $\|\mathsf W\|_2=1$. All of these speeds are bounded by $S$, so the slow block is contractive under the Courant condition; together with the power boundedness of the full triangular symbol, which the calculation below verifies along with the degenerate fields, this proves sufficiency for forward Euler.

A resolved fastest wave has speed of magnitude $S$ and checkerboard factor $1-2\nu S$, which grows for $\nu S>1$, so the condition is also necessary. For SSP-RK2, $\mathsf G_{\rm RK2}=\tfrac12(\tenI+\mathsf G_{\rm FE}^2)$ gives sufficiency, while the same checkerboard has factor $1-2\nu S+2(\nu S)^2>1$ beyond the boundary.
\end{proof}

At rest the bound reduces to $\nu c_f/\sqrt{\muA}\leq1$, and at $\rA=0$ it recovers the ideal-MHD limit $\nu(|u_n|+c_f)\leq1$.

We now derive the linearised flux used in the proof above, taking $\rho_A$ uniform and frozen and using the conserved energy $e_B$. Only the base values of the outer wave speeds enter the linearisation, since their first variations multiply vanishing state jumps; by contrast, we retain the variations of $S_M$ and $p_T^*$. We begin with a nondegenerate state ($B_n,B_t>0$).

\subsection{Symmetric wave coordinates}

We rotate the transverse field into $(B_n,B_t,0)$ and reverse its sign if necessary. We may also subtract any constant transverse background velocity without affecting the jump relations or linearised fluxes, because the resulting shifts in conserved transverse momentum and energy add only constants proportional to the uniform $\rho_A$; this leaves the normal frame and $u=u_n$ unchanged. With
\begin{equation}
g=1+\rho_A/\rho,\quad a^2=\gamma p/\rho,\quad
b=B_n/\sqrt\rho,\quad t=B_t/\sqrt\rho,\quad
c=c_f,\quad s=c_s,
\end{equation}
the ideal magnetosonic identities are
\begin{equation}
c^2+s^2=a^2+b^2+t^2,\qquad cs=ab,\qquad c>b>s>0.
\label{eq:tw_hlld_dispersion}
\end{equation}
We introduce the normalised perturbations
\begin{equation}
\mathbf q=\begin{pmatrix}\delta p/(\rho a)\\\delta B_t/\sqrt\rho\end{pmatrix},\qquad
\mathbf v=\sqrt g\begin{pmatrix}\delta u_n\\\delta u_t\end{pmatrix},\qquad
\mathsf N=\begin{pmatrix}a&0\\t&-b\end{pmatrix}.
\end{equation}
Their physical wave matrix is symmetric:
\begin{equation}
\mathsf A_{\rm ms}=\begin{pmatrix}
u\tenI_2&\mathsf N/\sqrt g\\
\mathsf N^T/\sqrt g&(u/g)\tenI_2
\end{pmatrix}.
\label{eq:tw_hlld_symmetric_matrix}
\end{equation}
Taking $\mathsf N=\mathsf U\operatorname{diag}(c,s)\mathsf V^T$, with $\mathbf q_k=\mathsf U_k$ and $\mathbf v_k=\mathsf V_k$ its unit singular vectors, splits the magnetosonic variables into fast and slow pairs. Each pair has the wave matrix
\begin{equation}
\mathsf A_k=\begin{pmatrix}u&k/\sqrt g\\k/\sqrt g&u/g\end{pmatrix},\qquad k=c,s,
\label{eq:tw_hlld_pair}
\end{equation}
whose eigenvalues obey $(g\lambda-u)(\lambda-u)=k^2$. The out-of-plane pair, ordered as $(\delta B_z/\sqrt\rho,-\sqrt g\,\delta u_z)$, has the wave matrix $\mathsf A_b$ of \autoref{eq:tw_hlld_lift}, and the entropy perturbation $\delta\rho/\rho-\delta p/(\rho a^2)$ is advected at $u$.

\subsection{Outer jumps and the inner wave strengths}

We write $[f]=f_R-f_L$, $\eta=\delta B_t/\sqrt\rho$, $\delta\pi=\delta p_T/\rho=a q_1+t\eta$, and $\alpha_\pm=\lambda_f^\pm$. The background impedances are $Z_\pm=g\alpha_\pm-u$. Linearising \autoref{eq:tw_hlld_contact} gives
\begin{equation}
\delta S_M=\frac{Z_+\delta u_{n,R}-Z_-\delta u_{n,L}-[\delta\pi]}{Z_+-Z_-},\qquad
\frac{\delta p_T^*}{\rho}=\delta\pi_L+Z_-(\delta S_M-\delta u_{n,L}).
\label{eq:tw_hlld_linear_contact}
\end{equation}
The outer Rankine--Hugoniot jumps, in the ordering $(q_1,\eta,v_1,v_2)$, are
\begin{equation}
\delta\mathbf z_\alpha^*-\delta\mathbf z_\alpha
=(\delta S_M-\delta u_{n,\alpha})
\begin{pmatrix}
a/(\alpha-u)\\
t(g\alpha-u)/(c^2-b^2)\\
\sqrt g\\
-\sqrt g\,bt/(c^2-b^2)
\end{pmatrix},\qquad \alpha=\alpha_-,\alpha_+.
\label{eq:tw_hlld_fast_jump}
\end{equation}
The pressure entry follows by expanding the energy jump with $e_B$ and the equation of state. Since $(g\alpha-u)(\alpha-u)=c^2$, the two vectors in \autoref{eq:tw_hlld_fast_jump} are true fast eigenvectors of \autoref{eq:tw_hlld_symmetric_matrix}. Thus the outer jumps vanish in the slow quotient, and the fast pair is an invariant subspace.

The transverse star-state differences simplify to
\begin{align}
[\delta u_t^*]&=[\delta u_t]+\frac{bt}{c^2-b^2}[\delta u_n],\nonumber\\
[\eta^*]&=[\eta]-\frac{t}{c^2-b^2}[\delta\pi].
\label{eq:tw_hlld_star_differences}
\end{align}
The second relation follows from substituting \autoref{eq:tw_hlld_linear_contact} into $\eta_\alpha^*=\eta_\alpha+tZ_\alpha(\delta S_M-\delta u_{n,\alpha})/(c^2-b^2)$. Both maps in \autoref{eq:tw_hlld_star_differences} annihilate the fast singular vector.

Let $q_s=\mathbf q_s^T\mathbf q$, $v_s=\mathbf v_s^T\mathbf v$, and denote the second component of $\mathbf v_s$ by $V_{s2}$. From $\mathsf N^T\mathbf q_s=s\mathbf v_s$, we obtain $U_{s2}=-rV_{s2}$ with $r=s/b=a/c$. \autoref{eq:tw_hlld_dispersion} then gives the exact jump identities
\begin{equation}
[\delta u_t^*]=\frac{[v_s]}{\sqrt g\,V_{s2}},\qquad
[\eta^*]=-\frac{r}{V_{s2}}[q_s].
\label{eq:tw_hlld_slow_strengths}
\end{equation}

Across each inner wave $\beta=\lambda_a^\pm$, the jump relations are
\begin{equation}
[\eta]_{\beta}=-\frac{g\beta-u}{b}[\delta u_t]_{\beta},\qquad
[\delta p]_{\beta}=0.
\label{eq:tw_hlld_inner_jump}
\end{equation}
The latter identity follows from the $e_B$ jump: its transverse magnetic-work term cancels the change in magnetic energy because $(g\beta-u)(\beta-u)=b^2$. Hence the inner variables $( -V_{s2}\eta^*,\sqrt g\,V_{s2}\delta u_t^*)$ have the exact two-wave decomposition of $\mathsf A_b$. By \autoref{eq:tw_hlld_slow_strengths}, their total jump is $\mathsf T[\mathbf z_s]$, where $\mathbf z_s=(q_s,v_s)^T$ and $\mathsf T=\operatorname{diag}(r,1)$. Projecting an inner jump back onto the slow quotient multiplies it by $\mathsf T$ again. If $\mathsf P_\pm$ are the orthogonal spectral projectors of $\mathsf A_b$, the projected inner jumps are therefore
\begin{equation}
\mathsf T\mathsf P_\pm\mathsf T[\mathbf z_s].
\end{equation}
Their sum is $\operatorname{diag}(r^2,1)[\mathbf z_s]$, and the remaining contact jump is $(1-r^2)\operatorname{diag}(1,0)[\mathbf z_s]$ travelling at $u$. Summing the speeds times these three jump maps gives $\mathsf A_s$; summing their absolute speeds gives the numerical viscosity
\begin{equation}
\mathsf D_s=\mathsf T|\mathsf A_b|\mathsf T
+|u|(1-r^2)\begin{pmatrix}1&0\\0&0\end{pmatrix}.
\label{eq:tw_hlld_slow_viscosity}
\end{equation}
This gives the compression in \autoref{eq:tw_hlld_compression} for either sign of $u$, without shifting the Riemann fan; at rest it reduces to $\mathsf D_s=\operatorname{diag}(s^2/b,b)/\sqrt g$.

For a pure fast perturbation the star differences vanish, so the outer waves alone give the exact fast upwind flux. The entropy and out-of-plane pairs are also resolved exactly. In the ordering (fast, slow, entropy, out-of-plane), the full viscosity is consequently
\begin{equation}
\widehat{\mathsf D}=\begin{pmatrix}
|\mathsf A_c|&\mathsf E&0&0\\
0&\mathsf D_s&0&0\\
0&0&|u|&0\\
0&0&0&|\mathsf A_b|
\end{pmatrix}.
\label{eq:tw_hlld_full_blocks}
\end{equation}
The physical matrix is block diagonal in these coordinates. The unspecified block $\mathsf E$ allows a slow perturbation to feed into the fast components; the slow block is a quotient, \textit{not} an invariant slow subspace.

\subsection{Contraction, neutral modes, and limiting fields}

For a real symmetric $\mathsf A$, the normal upwind matrix $\tenI-\nu[(1-\cos\theta)|\mathsf A|+i\sin\theta\mathsf A]$ has norm at most unity whenever $\nu\max|\lambda(\mathsf A)|\leq1$. Moreover,
\begin{equation}
\mathsf A_s=\mathsf W^T\operatorname{diag}(u,\mathsf A_b)\mathsf W,\qquad
\mathsf D_s=\mathsf W^T\operatorname{diag}(|u|,|\mathsf A_b|)\mathsf W.
\end{equation}
Since $\mathsf W^T\mathsf W=\tenI_2$, the slow amplification matrix $\mathsf G_s$ is a compression of that normal contraction, which proves the slow-block bound used in the proof of \autoref{prop:boris_hlld}; at a nondegenerate state, the inner and entropy speeds are strictly smaller in magnitude than $S$.

We next verify that the triangular coupling $\mathsf E$ cannot cause growth through a neutral Jordan block. For $\theta\neq0$, any neutral slow eigenvector must lift to a zero-speed eigenvector of the larger upwind matrix (since every nonzero inner Courant number lies strictly between $0$ and $1$) and must also be a zero-speed eigenvector of $\mathsf A_s$. For $0<r<1$, the zero-speed crossings occur at $u=0$ and $u=\pm b$ in the lifted system, whereas they occur at $u=\pm s$ in $\mathsf A_s$, so no common nonzero lifted vector exists; the slow block therefore has spectral radius strictly below unity. Resolved neutral modes are diagonal within their invariant subspace. Near $\theta=0$, the upper coupling scales as $O(\theta^2)$ while the distinct fast and slow frequencies separate at $O(\theta)$, so the coupling remains bounded as $\theta\to0$. Hence the full symbol is power bounded under the stated Courant condition, and SSP-RK2 preserves this property as a polynomial in $\mathsf G_{\rm FE}$.

At $b=0$, we set $r=a/c$ and $s=0$, which gives $\mathsf A_b=\operatorname{diag}(u,u/g)$ and reduces \autoref{eq:tw_hlld_slow_viscosity} to $\operatorname{diag}(|u|,|u|/g)$, so the limiting slow and out-of-plane modes are upwind (their two transport speeds need not coincide when $g>1$). For $t=0$ and $a\geq b$, we have $r=1$ and all wave pairs are upwind; for $t=0$ and $a<b$, the fast transverse pairs are upwind while the decoupled normal acoustic pair obeys the same compression with $s=a$ and $r=a/b$. Coincident cases are direct sums of these blocks, with no coupling between coincident neutral modes, and the limits $u=\pm b$ and $u=\pm c$ agree from both flux branches because a zero-speed wave contributes nothing to the numerical flux. Together, these limits cover the degenerate and sonic states under the continuous limiting flux, and the fastest resolved checkerboard gives sharpness as above.

We verify the fast-wave subspace, star-state jumps, and slow-block compression symbolically, and cross-check them by numerically differentiating the nonlinear time-weighted HLLD flux across $330$ states spanning $\muA\in[1,10^4]$ (including sonic flows, parallel fields, and $B_n\to0$); the numerical Jacobian matches the predicted blocks to a maximum relative residual of $1.1\times10^{-7}$. Fourier scans at $\nu S=0.999$ remain stable to machine precision for both integrators, whereas at $\nu S=1.001$ the fastest checkerboard amplification factors match $1.002$ (forward Euler) and $1.002002$ (SSP-RK2). Note that in numerical differentiation, strict wave-order checks can trigger fallback through round-off at a degenerate fan, whereas \autoref{prop:boris_hlld} uses the continuous limiting flux.

\subsection{The production two-inertia HLLD flux}
\label{ssec:production_hlld}

The production HLLD solver of \honghu{} and the \quokka{} feature branch (\aref{ssec:two_inertia_fluxes}) applies the same side-indexed construction across its five-wave fan. With the outer speeds of \autoref{eq:adaptive_face_speeds}, replacing $\rho_A$ by $\rho_{A,\alpha}$ in \autoref{eq:tw_hlld_contact} gives $C_\alpha$, $S_M$, and $\rho^*_\alpha$. The star total pressure includes the low-Mach factor $\phi$ of \citet[][Eqs.~14--16]{Minoshima21a},
\begin{equation}
p_T^*=\frac{C_Rp_{T,L}-C_Lp_{T,R}+\phi\,C_LC_R(u_{n,R}-u_{n,L})}{C_R-C_L},
\end{equation}
which reduces to \autoref{eq:tw_hlld_contact} when $\phi=1$. Writing $D_\alpha=C_\alpha(S_\alpha-S_M)-B_n^2$, the transverse velocity and field of the star state on side $\alpha$ are
\begin{equation}
\vecu^*_{t,\alpha}=\vecu_{t,\alpha}-\frac{B_n(S_M-u_{n,\alpha})}{D_\alpha}\vecB_{t,\alpha},\qquad
\vecB^*_{t,\alpha}=\frac{C_\alpha(S_\alpha-u_{n,\alpha})-B_n^2}{D_\alpha}\vecB_{t,\alpha},
\end{equation}
and are left unchanged where $|D_\alpha|<10^{-4}p_T^*$. With $\vecu^*_\alpha=(S_M,\vecu^*_{t,\alpha})$, the auxiliary star energy in the variables of \autoref{eq:tw_state} satisfies
\begin{equation}
(S_\alpha-S_M)\,e^*_{B,\alpha}=S_\alpha e_{B,\alpha}-u_{n,\alpha}(e_\alpha+p_{T,\alpha})+p_T^*S_M
+B_n(\vecu_\alpha\cdot\vecB_\alpha-\vecu^*_\alpha\cdot\vecB^*_\alpha)-\tfrac12\rho_{A,\alpha}S_M|\vecu^*_\alpha|^2,
\end{equation}
where $e_\alpha\equiv e_{\mathrm{tot},\alpha}$ and $e_{B,\alpha}=e_\alpha+\tfrac12\rho_{A,\alpha}|\vecu_\alpha|^2$. The inner Alfv\'en speeds $S^*_\alpha$ are the roots of \autoref{eq:tw_hlld_inner} evaluated with $\rho_{A,\alpha}$ and clamped to $[S_L,S_R]$; where $\vecB$ lies along the normal and $v_A>a$ they coincide with the fast speed. Setting $K_\alpha=\rho^*_\alpha(S^*_\alpha-S_M)+\rho_{A,\alpha}S^*_\alpha$, the double-star state has $\vecu^{**}=(S_M,\vecu^{**}_t)$ with
\begin{equation}
\vecu^{**}_t=\frac{K_R\vecu^*_{t,R}-K_L\vecu^*_{t,L}+B_n(\vecB^*_{t,R}-\vecB^*_{t,L})}{K_R-K_L},\qquad
\vecB^{**}_t=\frac12\sum_{\alpha=L,R}\left[\vecB^*_{t,\alpha}-\frac{K_\alpha}{B_n}\bigl(\vecu^{**}_t-\vecu^*_{t,\alpha}\bigr)\right],
\end{equation}
where the two terms in the mean are identical in exact arithmetic, and double-star auxiliary energy
\begin{equation}
e^{**}_{B,\alpha}=e^*_{B,\alpha}-\frac{\tfrac12\rho_{A,\alpha}S_M\bigl(|\vecu^{**}|^2-|\vecu^*_\alpha|^2\bigr)
+B_n\bigl(\vecu^{**}_t\cdot\vecB^{**}_t-\vecu^*_{t,\alpha}\cdot\vecB^*_{t,\alpha}\bigr)}{S^*_\alpha-S_M}.
\end{equation}
When $B_n=0$ or $K_R\leq K_L$, the double-star states reduce to the star states. On the side $\alpha$ of $S_M$ containing the face, the HLLD flux is $\mathbf F_\alpha+S_\alpha(\mathbf Q^*_\alpha-\mathbf Q_\alpha)$ when the face lies between $S_\alpha$ and $S^*_\alpha$, and $\mathbf F_\alpha+S_\alpha(\mathbf Q^*_\alpha-\mathbf Q_\alpha)+S^*_\alpha(\mathbf Q^{**}_\alpha-\mathbf Q^*_\alpha)$ when it lies between $S^*_\alpha$ and $S_M$, evaluated with $\mathbf Q$ at $\rho_{A,\alpha}$. The solver falls back to the two-inertia HLL flux of \autoref{eq:adaptive_hll_flux} if $S_M\notin[S^*_L,S^*_R]$ or $\rho^*_\alpha\leq0$, and blends the two fluxes with the shock-sensor weight $\theta_{\rm s}$ of \citet[][Eq.~10]{Minoshima21a}, $\mathbf F=\theta_{\rm s}\mathbf F_{\rm HLLD}+(1-\theta_{\rm s})\mathbf F_{\rm HLL}$. For a uniform physical state this returns the exact ideal flux for any $(\rho_{A,L},\rho_{A,R})$, and for $\rho_{A,L}=\rho_{A,R}=0$ it coincides with the ideal HLLD solver of \citet{Miyoshi05a} and \citet{Minoshima21a}.

Both \honghu{} and the \quokka{} feature branch implement these formulas with the low-Mach star-pressure correction, HLL shock blend, and fallback branches described above. When differentiating the production flux, the corrected star pressure enters at first order, whereas at a regular uniform state the shock blend departs from the HLLD flux by $(1-\theta_{\rm s})$ times the HLLD--HLL flux difference, both $O(\epsilon)$, and therefore leaves the linearisation unchanged; active fallbacks and constrained-transport EMFs lie outside our linearised analysis.

\end{document}